\documentclass[aps,prl,twocolumn,nofootinbib]{revtex4-2}
\usepackage{amsmath,amssymb}

\usepackage{xcolor}
\usepackage{tikz}

\definecolor{darkblue}{rgb}{0.15,0.35,0.65}
\definecolor{reddish}{rgb}{0.65, 0.2, 0.2}
\definecolor{darkgreen}{RGB}{50,150,0}

\usepackage[linktocpage=true]{hyperref}
\hypersetup{
colorlinks=true,
citecolor=darkblue,
linkcolor=darkblue,
urlcolor=darkblue,
pdfauthor={},
pdftitle={},
pdfsubject={}
}

\newcommand{\sgn}{\operatorname{sgn}}

\begin{document}

\title{Cubic Love numbers of Schwarzschild black holes: symmetry and general multipoles}

\author{Julio Parra-Martinez}
\email{julio@ihes.fr}
\author{Alessandro Podo}
\email{podo@ihes.fr}
\affiliation{Institut des Hautes \'Etudes Scientifiques, 91440 Bures-sur-Yvette, France}

\date{\today}

\begin{abstract}
Schwarzschild black holes have zero static Love numbers at linear and quadratic order and a spurionic symmetry of the time-independent sector of General Relativity explains their naturalness and the absence of running. If in addition the response is analytic in the mass around $M=0$, the same argument implies their vanishing.
A nonzero cubic Love number was recently reported for pure octupolar ($\ell=3$) tides, at 15th post-Newtonian (PN) order, and attributed to a breaking of the symmetry by the imposed boundary condition: regularity at the horizon. We show that the symmetry is not broken by the boundary condition, which is mapped to itself. Instead, the boundary condition can be non-analytic in $M$, which leads to non-vanishing Love numbers compatible with the symmetry. We discuss how the selection rules explain why such an effect can enter only starting from cubic order. Furthermore, exploiting the symmetry, we are able to reduce the computation of this response to a single integral of the cubic source over the black-hole interior, which we are able to evaluate in closed form for general multipoles. This confirms the 15PN result and extends it to general cubic Love numbers in the electric sector, including the three leading operators coupling two $\ell=2$ and two $\ell=3$ fields, which enter at 13PN.  Interestingly, these leading tides have a non-generic perfect-square structure, with positive coefficient. All cubic Love numbers not forced to vanish by axisymmetry are nonzero and of natural size.

\end{abstract} 

\maketitle

\paragraph*{\textbf{\textup{Introduction.}}---}

The study of the tidal response of compact objects is a rich arena which allows one to probe strong gravity, theoretically and observationally~\cite{Rodriguez:2026iot,Chakraborty:2026qru}.
In particular, the static tidal response of Schwarzschild black holes has been found to vanish at linear~\cite{Fang:2005qq,Damour:2009vw,Binnington:2009bb,Kol:2011vg,Hui:2020xxx} and quadratic~\cite{Riva:2023rcm,Iteanu:2024dvx} order, and for axisymmetric tides~\cite{Gurlebeck:2015xpa,Poisson:2021yau,
Combaluzier-Szteinsznaider:2024sgb,Kehagias:2024rtz}. In Ref.~\cite{Parra-Martinez:2025bcu} the naturalness of these zeros~\cite{Porto:2016zng,Charalambous:2021kcz,Hui:2021vcv} and the absence of running were explained by an accidental symmetry of static General Relativity (GR), broken by the Schwarzschild background but restored by the spurionic transformation rule $M\to-M$. If the response is analytic in $M$, the selection rules forbid nonlinear static Love numbers to all orders. A recent explicit computation~\cite{Bucciotti:2026ydb} found a nonzero cubic Love number for an octupolar tide, and attributed it to a horizon boundary condition that breaks the symmetry.

In this work we discuss the consistency of this finding with the spurionic symmetry of Ref.~\cite{Parra-Martinez:2025bcu} and generalize the matching computation to general cubic Love numbers for gravito-electric tidal fields $E_{ij\dots}$. 
We confirm that the axisymmetric cubic response vanishes, by explicit computation, and find that the leading nonzero one arises from the coupling of two quadrupolar and two octupolar fields, at 13PN. We also derive an integral formula that determines the cubic Love numbers from the linear and quadratic solutions alone, without a full solution of the cubic equations: the tidal response is a decaying mode, Eq.~\eqref{eq:ubgen}, whose amplitude is determined by a single integral, Eq.~\eqref{eq:I}. This allows us to obtain a general closed-form expression for cubic Love numbers. The response does not break the spurionic symmetry, which (contrary to the claim in \cite{Bucciotti:2026ydb}) maps the boundary condition to itself; but a non-vanishing response  arises because this boundary condition is not analytic in $M$.

\paragraph*{\textbf{\textup{Static sector and spurion symmetry.}}---}
We set $G=c=1$. We focus on static, purely electric perturbations for which~\cite{Kol:2007bc,Kol:2011vg,Parra-Martinez:2025bcu}
\begin{equation}\label{eq:metric}
ds^2=-e^{2\phi}dt^2+e^{-2\phi}\gamma_{ij}\,dx^i dx^j .
\end{equation}
The vacuum equations,
\begin{equation}\label{eq:eom}
\Delta_\gamma\phi=0,\qquad R_{ij}[\gamma]=2\,\partial_i\phi\,\partial_j\phi ,
\end{equation}
are invariant under $\phi\to-\phi$ at fixed $\gamma_{ij}$, the Buchdahl reflection~\cite{Buchdahl:1959nk} to which the symmetry of Ref.~\cite{Parra-Martinez:2025bcu} reduces here. The Schwarzschild background is
\begin{equation}\label{eq:bg}
e^{2\bar\phi}=\frac{x-1}{x+1},\qquad \bar\gamma=M^2\big[dx^2+(x^2-1)\,d\Omega^2\big],
\end{equation}
with
\begin{equation}\label{eq:x}
x=\frac rM-1=\frac RM+\frac M{4R},
\end{equation}
where $r$ is the Schwarzschild radial coordinate and $R$ the isotropic one. The horizon is at $x=1$ and the singularity at $x=-1$. Defining $X=M/2R$, we have $x=(1+X^2)/2X$ and $e^{2\bar\phi}=(\frac{1-X}{1+X})^2$, $\bar\gamma_{ij}={(1-X^2)^2\delta_{ij}}$.

The spurionic symmetry leading to selection rules is~\cite{Kol:2011vg,Parra-Martinez:2025bcu}
\begin{equation}\label{eq:spurion}
(\phi,\,M,\,\mathcal E)\;\longmapsto\;(-\phi,\,-M,\,-\mathcal E)\qquad\text{at fixed }\gamma_{ij},\,R ,
\end{equation}
with $\mathcal E$ the tidal amplitude, $\phi\simeq \mathcal E R^\ell Y_{\ell m}$ at large $R$. At fixed $R$, $M\to-M$ is $x\to-x$, and Eq.~\eqref{eq:bg} is invariant. Expanding $\phi=\bar\phi+\sum_{n\ge1}\varepsilon^n\,\phi^{(n)}$, with $\varepsilon=\mathcal EM^\ell$, the amplitude transforms as $\varepsilon\to\sigma_\ell\varepsilon$, $\sigma_\ell=(-1)^{\ell+1}$. A family of solutions, with profiles $\phi^{(n)}_\pm(x)$ for $M\gtrless0$, is \emph{symmetric} if $\phi^{(n)}_-(x)=-\sigma\,\phi^{(n)}_+(-x)$, with $\sigma$ the spurion charge of the amplitude multiplying $\phi^{(n)}$. If it is also analytic in $M$, a single function describes both signs and
\begin{equation}\label{eq:parity}
\phi^{(n)}(-x)=-\sigma\,\phi^{(n)}(x) \, .
\end{equation}
We call such solutions \emph{covariant}. At fixed $R$, Eq.~\eqref{eq:parity} allows only terms $\mathcal E^nM^jR^{\sum_{i=1}^n\ell_i-j}$ with $n+j$ odd~\cite{Parra-Martinez:2025bcu}. A cubic Love number appears as $\mathcal E^3M^{|\vec\ell|+1}R^{-\ell-1}$, with $\ell$ the multipole of the response and $|\vec\ell|=\sum_{i=1}^{n+1}\ell_i$ even, so $n+j=|\vec\ell|+4$ is even and the term is excluded. Whether the black-hole solution is covariant depends on its boundary condition, to which we return after computing an example.

\paragraph*{\textbf{\textup{Perturbations in Regge--Wheeler gauge.}}---}
As in Ref.~\cite{Iteanu:2024dvx}, we impose Regge--Wheeler (RW) gauge~\cite{Regge:1957td} order by order, here on $\gamma_{ij}$, with the same parametrization of the perturbation:
\begin{equation}\label{eq:RW}
\begin{split}
\tfrac{\gamma}{M^2}={}&(1+H_2)\,dx^2-2\epsilon_A{}^{C}\partial_Ch_1\,dx\,d\theta^A\\
&+(x^2-1)(1+K)\,d\Omega^2 .
\end{split}
\end{equation}
We expand $\phi^{(n)}=\sum_{\ell m}\phi^{(n)}_{\ell m}(x)\,Y_{\ell m}$, and likewise $H_2$, $K$ and $h_1$, in orthonormal spherical harmonics with the Condon--Shortley phase. For $\ell\ge2$ these conditions fix the gauge completely; their relation to standard RW gauge and the $\ell=0,1$ sectors are discussed in App.~\ref{app:gauge}. At order $n$ and for $\ell\ge2$, with $L=\ell(\ell+1)$, the angular equations determine $H_{2,\ell m}$ and $K_{\ell m}$; the axial function $h_{1,\ell m}$ is algebraic (so the axial sector carries no response); and each mode $\phi_{\ell m}:=\phi^{(n)}_{\ell m}$ obeys
\begin{equation}\label{eq:master}
\mathcal L_\ell\phi_{\ell m}:=\big((x^2-1)\phi_{\ell m}'\big)'-\Big(L+\frac4{x^2-1}\Big)\phi_{\ell m}=S_\ell ,
\end{equation}
with $S_\ell$ built from lower orders (App.~\ref{app:gauge}). The homogeneous equation ($S_\ell=0$) is the associated Legendre equation of order two in $x$. Its solutions are the associated Legendre functions $P^2_\ell(x):=-(x^2-1)P_\ell''(x)$ and $Q^2_\ell(x):=-(x^2-1)Q_\ell''(x)$. We normalize them as
\begin{equation}\label{eq:TD}
\begin{split}
T_\ell&=-\frac{2^\ell(\ell!)^2}{\ell(\ell-1)(2\ell)!}\,P^2_\ell(x)=x^\ell+\dots,\\
D_\ell&=-\frac{(2\ell)!}{2^\ell(\ell!)^2(\ell+1)(\ell+2)}\,Q^2_\ell(x)=\frac{x^{-\ell-1}}{2\ell+1}+\dots,
\end{split}
\end{equation}
so that $(x^2-1)\,{\rm Wr}[T_\ell,D_\ell]=-1$, with ${\rm Wr}[f,g]=fg'-gf'$ the Wronskian. $T_\ell$ is a polynomial of parity $(-1)^\ell$; $D_\ell$ has parity $(-1)^{\ell+1}$ and is singular at $x=\pm1$. For instance,
\begin{equation}\label{eq:T3D3}
\begin{split}
T_3&=x(x^2-1),\\
D_3&=\tfrac{15}{8}\Big[\tfrac{T_3}2\log\tfrac{x+1}{x-1}-x^2+\tfrac23+\tfrac{2}{15(x^2-1)}\Big].
\end{split}
\end{equation}
Horizon regularity requires $\phi_{\ell m}$, $H_{2,\ell m}$ and $K_{\ell m}$ analytic at $x=1$.

\paragraph*{\textbf{\textup{The obstruction.}}---}
We work up to cubic order, where in our gauge the lower orders are covariant polynomials and $S_\ell$ and $\phi_{\ell m}$ are regular for $|x|<1$. Consider the positive $M$ solution $\phi_{+,\ell m}$ and 
\begin{equation}
W := (x^2-1)\,{\rm Wr}[T_\ell,\phi_{+,\ell m}]. 
\end{equation}
As we prove in App.~\ref{app:decaying}, Eq.~\eqref{eq:master} implies $W'=T_\ell S_\ell$.

Since $\phi_{+,\ell m}$ is regular at the horizon, the factor $x^2-1$ gives $W(1)=0$. If it is also covariant, Eq.~\eqref{eq:parity} implies $W(-1)=0$. Integrating $W'$ from $x=-1$ to $x=1$, a covariant and regular solution exists only if $I_\ell=0 $, where
\begin{equation}\label{eq:I} 
I_\ell:=\int_{-1}^{1}T_\ell\,S_\ell\,dx .
\end{equation}

In fact we can prove more. Write $\phi_{+,\ell m}=\phi^{\rm s}_{\ell m}+\phi^{\rm b}_{\ell m}$, with $\phi^{\rm s,b}_{\ell m}:=\frac12[\phi_{+,\ell m}(x)\mp\sigma\phi_{+,\ell m}(-x)]$, where $\phi_{+,\ell m}$ is analytically continued to $x<-1$. Here $\phi^{\rm s}_{\ell m}$ has the terms with $n+j$ odd, and $\phi^{\rm b}_{\ell m}$ the ones with $n+j$ even, such as those associated with Love numbers. Since the lower-order (linear and quadratic) solutions are covariant, $-\sigma\phi_{+,\ell m}(-x)$ solves the same equation as $\phi_{+,\ell m}(x)$. $\phi^{\rm b}_{\ell m}$ is thus a solution of the homogeneous equation $\mathcal L_\ell\phi^{\rm b}_{\ell m}=0$. As we prove in App.~\ref{app:decaying},
\begin{equation}\label{eq:ubgen}
\phi^{\rm b}_{\ell m}=\frac{I_\ell}{2}\,D_\ell+a\,T_\ell ,
\end{equation}
with $I_\ell$ given by Eq.~\eqref{eq:I}.
Up to the growing mode $a\,T_\ell$, which only reflects the branch of the logarithm at $x<-1$, $\phi^{\rm b}_{\ell m}$ is a pure decaying mode, with leading term $k\,x^{-\ell-1}$. Its coefficient, $k=I_\ell/[2(2\ell+1)]$, is the response that the Love numbers must reproduce. The Love numbers thus require only the cubic source and one integral over the black-hole interior, $|x|\le1$, with no need to solve the cubic equation or isolate its logarithmic and rational parts. As we discuss in App.~\ref{app:decaying}, Eq.~\eqref{eq:ubgen} is the same in all covariant gauges. 

The parity of $T_\ell S_\ell$ shows at once which channels can contribute, and a systematic computation of different channels becomes practical. At linear order there is no source, so $I_\ell=0$.
At quadratic order $T_\ell S_\ell$ is odd under $x\to -x$ and again $I_\ell=0$, consistent with the vanishing of quadratic Love numbers~\cite{Riva:2023rcm,Iteanu:2024dvx}, where a similar vanishing integral appeared, in different variables.

At cubic order the source depends on the quadratic solution, which horizon regularity fixes only up to growing modes $c_\ell T_\ell$. They are set by the boundary condition at large $x$ and are external data. The spurion analysis requires covariant data, and Eq.~\eqref{eq:parity} fixes each $c_\ell$ uniquely. $H_{2,\ell m}$ is then fixed by the lower orders and $K_{\ell m}$ by $\phi_{\ell m}$ through the projected equations of App.~\ref{app:gauge}. Both have the covariant parity, as the symmetry requires, which checks the computation. The Wilson coefficients of the worldline action do not depend on this choice, but for a non-covariant choice $\phi^{\rm b}_{\ell m}$ no longer isolates them.

\paragraph*{\textbf{\textup{An example.}}---}
Consider the $(2,2,3,3)$ tide
\begin{equation}\label{eq:tide}
\phi^{(1)}=p\,T_2Y_{21}+q\,T_3Y_{31},
\end{equation}
with dimensionless amplitudes $p$ and $q$ and its linear $K$ ($H_2$ vanishes at linear order). We compute the $p^2q$ response along $Y_{33}$; mode functions below are coefficients of $p^2$, $pq$ or $p^2q$. The quadratic fields have $m=2$: polar $\ell=2,4$ from $p^2$ and $\ell=3,5$ from $pq$, and axial $\ell=2,4$ from $pq$ only, since the axial coupling is antisymmetric in the two tides. The covariant horizon-regular quadratic fields are polynomials, given in App.~\ref{app:explicit}. Since the background is spherically symmetric, Eq.~\eqref{eq:master} holds separately for each $(\ell,m)$, so the response along $Y_{33}$ needs only the $\ell=3$ component of the cubic source,
\begin{equation}\label{eq:S3main}
S_3=-\tfrac{7\sqrt{15}}{660\pi}\,T_3\big(110x^4-2331x^2+667\big),
\end{equation}
so that
\begin{equation}\label{eq:Ivalue}
I_3=\frac{224\sqrt{15}}{1485\pi}\neq0 .
\end{equation}
The horizon-regular solution is
\begin{equation}\label{eq:u3}
\begin{split}
\phi^{(3)}_{+,33}&=\alpha_3\,T_3\log(x+1)+\mathcal R(x),\\
\alpha_3&=\frac{14\sqrt{15}}{99\pi}=\frac{15}{16}\,I_3 ,
\end{split}
\end{equation}
up to a multiple of $T_3$, with $\mathcal R$ rational, vanishing at $x=1$, and with a simple pole at the singularity $x=-1$ of residue $-I_3/8$. The solution is analytic at $x=1$. For $x>1$ it obeys the exact identity
\begin{equation}\label{eq:defect}
\phi^{(3)}_{+,33}(x)+\phi^{(3)}_{+,33}(-x)=I_3\,D_3(x)-i\pi\,\alpha_3\,T_3(x),
\end{equation}
with $\log(1-x)=\log(x-1)+i\pi$; for $|x|<1$ the same identity holds without the last term, with $\log|\frac{x+1}{x-1}|$ in $D_3$. The amplitude $p^2q$ has charge $\sigma_2^2\sigma_3=1$, so this is Eq.~\eqref{eq:ubgen}:
\begin{equation}\label{eq:ub}
\phi^{\rm b}_{33}-a\,T_3=\frac{I_3}2\,D_3=\frac{16\sqrt{15}}{1485\pi}\,x^{-4}+O(x^{-6}),
\end{equation}
so $k=16\sqrt{15}/(1485\pi)$. The octupolar tide of Ref.~\cite{Bucciotti:2026ydb} and more general tides are treated similarly in Apps.~\ref{app:explicit} and \ref{app:operators}.

\paragraph*{\textbf{\textup{Non-analyticity of the boundary condition.}}---}
Expanded in $M/R$ at fixed $R$ (the expansion converges on the whole exterior), every term of Eq.~\eqref{eq:u3} has $n+j$ odd except the decaying part, 
\begin{equation}
    \phi^{\rm b}_{33}=\frac{16\sqrt{15}}{1485\pi}\left[\left(\frac MR\right)^4+\frac13\left(\frac MR\right)^6+\dots\right]\,.
\end{equation} 
The logarithm $\alpha_3T_3\log(R/M)$ is discussed below.

The reason is the boundary condition. For $M>0$ we impose regularity at the horizon, $R_\star=M/2$. Since $R_\star$ does not transform under Eq.~\eqref{eq:spurion}~\cite{Parra-Martinez:2025bcu}, the image is the $M<0$ problem with regularity at the same radius, $R_\star=|M|/2$, which corresponds to $r=0$ of the negative-mass geometry. The condition, regularity at $x=\sgn M$ ($M/R_\star=2\sgn M$), is thus mapped to itself, and the family of solutions it selects is symmetric. But it depends on $M$ through $\sgn M$, so it is not analytic. As a consequence the solution can depend on $M$ non-analytically: its decaying term along $Y_{33}$ is
\begin{equation}\label{eq:sgnM}
\frac{16\sqrt{15}}{1485\pi}\,\frac{\mathcal E_2^2\mathcal E_3\sgn(M)\,M^{11}}{R^4}
=\frac{16\sqrt{15}}{1485\pi}\,\frac{\mathcal E_2^2\mathcal E_3|M|^{11}}{R^4},
\end{equation}
with $p=\mathcal E_2M^2$ and $q=\mathcal E_3M^3$. This is invariant under the spurionic symmetry in Eq.~\eqref{eq:spurion} but non-analytic at $M=0$.

Reference~\cite{Bucciotti:2026ydb} realizes the symmetry instead as Buchdahl reflection combined with $r\to2M-r$ at fixed $M$. Both realizations act identically on functions of $x$ and map regularity at $x=1$ to regularity at $x=-1$; they differ only in how the image is read: at the same $M$, where $x=-1$ is the singularity and the condition appears broken~\cite{Bucciotti:2026ydb}, or at $-M$ and fixed $R$, where $x=-1$ is again $R=R_\star$~\cite{Parra-Martinez:2025bcu}. Continuing the $M>0$ solution analytically to $M<0$ gives functions of $x\le-1$ singular at $R=|M|/2$, outside the family of solutions regular at $x=\sgn M$. The apparent breaking reflects this. It is analyticity, not the symmetry, that fails.

The logarithm is a second non-analyticity. In the symmetric family it is $\alpha_3T_3\log(R/|M|)=\alpha_3T_3[\log(R/\mu)+\log(\mu/|M|)]$. The first term is the running of the cubic tidal field in the EFT (App.~\ref{app:decaying}), and the non-analytic $\log|M|$ only enters the renormalized cubic tide, a growing mode.

\emph{Logarithm and Love number.} The two non-analyticities are nevertheless tied. With polynomial lower orders, horizon regularity makes the logarithm exactly $\log({x+1})=\log(r/M)$, with no $\log(x-1)$, and Eq.~\eqref{eq:ubgen} fixes its coefficient $\alpha_\ell$ through the same integral as the decaying term (see App.~\ref{app:decaying}). With $d_\ell$ the coefficient of $\frac12T_\ell\log\frac{x+1}{x-1}$ in~$D_\ell$,
\begin{equation}\label{eq:loglove}
(2\ell+1)k=\frac{I_\ell}{2}=\frac{\alpha_\ell}{d_\ell},\quad
d_\ell=\frac{\ell(\ell-1)\,[(2\ell)!]^2}{4^\ell(\ell!)^4(\ell+1)(\ell+2)},
\end{equation}
so that $d_3=15/8$ and $k=8\alpha_3/105$ in the example. For tides $\ell_1,\dots,\ell_n$, spatial parity on the sphere gives $\ell\equiv\sum_i\ell_i$ (mod 2), so the selection rule permits the logarithm, $\mathcal E^nM^jR^\ell\log(R/|M|)$ with $j=\sum_i\ell_i-\ell$, only for odd $n$, and the decaying term, with $j=\sum_i\ell_i+\ell+1$, only for even $n$. Equation~\eqref{eq:loglove} thus excludes both at quadratic order, where the logarithm is forbidden, and, at cubic order, ties the allowed logarithm to a Love number with $n+j$ even. Since the logarithm comes from the minimal point mass alone, the cubic Love numbers could be obtained from the coefficient of $\mathcal E^3M^jR^{\ell}\log R$, $j=|\vec\ell|-2\ell$, in the point-particle EFT. The horizon dynamics determines only the factor $d_\ell$ in Eq.~\eqref{eq:loglove}, whereas $\alpha_\ell$ is universal and computable in the EFT.

\paragraph*{\textbf{\textup{Love numbers.}}---}
We use the worldline EFT definition of the electric tidal moments~\cite{Goldberger:2004jt,Porto:2005ac,Parra-Martinez:2025bcu,Iteanu:2024dvx}, $(\partial E)_\ell:=\partial_{\langle i_1}\cdots\partial_{i_{\ell-2}}E_{i_{\ell-1}i_\ell\rangle}=\partial_{\langle i_1}\cdots\partial_{i_\ell\rangle}\phi_{\rm tide}$, where angle brackets denote the symmetric trace-free part. In explicit contractions, we write the components as $E_{ab}$, $E_{ijk}$, \dots, and write the quartic couplings as
\begin{equation}\label{eq:Stidal}
S^{(3)}_{\rm Love}=\int d\tau\,\sum_i\lambda^{(E)}_{\vec\ell,3,i}\,O_i(E)=:\int d\tau\,\mathcal L_{\rm tidal},
\end{equation}
where, as in Ref.~\cite{Parra-Martinez:2025bcu}, $n=3$ is the order in the tide and each $O_i$ contracts four tidal moments with $|\vec\ell|$ indices in total. We factor out the power of $M$ following from dimensional analysis, and write $\lambda^{(E)}_{\vec\ell,3,i}=\kappa^{(\vec\ell)}_i M^{|\vec\ell|+1}$. For a companion of mass $m$ at distance $d$, $(\partial E)_\ell\sim m/d^{\ell+1}$, so such a coupling is suppressed by $(M/d)^{|\vec\ell|+3}$ relative to the Newtonian interaction and enters at $(|\vec\ell|+3)$PN order. We label couplings and operators by their multipoles, e.g.\ $\kappa^{(2233)}_i$ and $O^{(2233)}_i$ for $\vec\ell=(2,2,3,3)$, and drop the label when $\vec\ell$ is clear. Varying $S^{(3)}_{\rm Love}$ gives the induced field
\begin{equation}\label{eq:resp}
\phi_{\rm resp}=(2\ell-1)!!\,P_{i_1\cdots i_\ell}\,n^{i_1}\cdots n^{i_\ell}/R^{\ell+1} ,
\end{equation}
where $n^i=x^i/R$ and $P_{i_1\cdots i_\ell}$ is the symmetric trace-free part of $\partial\mathcal L_{\rm tidal}/\partial E_{i_1\cdots i_\ell}$.
We match $\phi_{\rm resp}$ to $\phi^{\rm b}_{\ell m}$. The minimal point-mass field contributes no such term: with covariant external data it is symmetric and analytic in $M$ in dimensional regularization, while the term $\mathcal E^3M^{|\vec\ell|+1}R^{-\ell-1}$ has $n+j$ even and is not generated. 

\begin{figure}[t]
\centering
\begin{tikzpicture}[x=1cm,y=1cm,line cap=round,
  tide/.style={line width=0.6pt},
  resp/.style={line width=0.6pt,dash pattern=on 2pt off 1.5pt},
  exch/.style={line width=1.3pt},
  vtx/.style={circle,fill,inner sep=1.1pt},
  leg/.style={font=\scriptsize,inner sep=1.5pt},
  term/.style={font=\footnotesize}]
\begin{scope}[xshift=0cm]
\draw[tide] (-0.6,0.6)node[leg,left]{1}--(0,0) (-0.6,-0.6)node[leg,left]{2}--(0,0) (0.6,0.6)node[leg,right]{3}--(0,0);
\draw[resp] (0.6,-0.6)node[leg,right]{4}--(0,0);
\node[vtx] at (0,0){};
\node[term] at (0,-1.1){$I_{\rm c}$};
\end{scope}
\begin{scope}[xshift=2.15cm]
\draw[tide] (-0.8,0.6)node[leg,left]{1}--(-0.32,0) (-0.8,-0.6)node[leg,left]{2}--(-0.32,0) (0.8,0.6)node[leg,right]{3}--(0.32,0);
\draw[resp] (0.8,-0.6)node[leg,right]{4}--(0.32,0);
\draw[exch] (-0.32,0)--node[leg,above]{$J$}(0.32,0);
\node[vtx] at (-0.32,0){}; \node[vtx] at (0.32,0){};
\node[term] at (0,-1.1){$I_J(12|34)$};
\end{scope}
\begin{scope}[xshift=4.35cm]
\draw[tide] (-0.6,0.6)node[leg,left]{1}--(0,0.3) (0.6,0.6)node[leg,right]{3}--(0,0.3) (-0.6,-0.6)node[leg,left]{2}--(0,-0.3);
\draw[resp] (0.6,-0.6)node[leg,right]{4}--(0,-0.3);
\draw[exch] (0,0.3)--node[leg,left]{$J$}(0,-0.3);
\node[vtx] at (0,0.3){}; \node[vtx] at (0,-0.3){};
\node[term] at (0,-1.1){$I_J(13|24)$};
\end{scope}
\begin{scope}[xshift=6.35cm]
\draw[tide] (-0.6,0.6)node[leg,left]{1}--(0,0.3) (-0.6,-0.6)node[leg,left]{2}--(0,-0.3);
\draw[tide] (0.9,0.6)node[leg,right]{3}--(0,-0.3);
\draw[white,line width=2.6pt] (0.6,-0.3)--(0.3,0);
\draw[resp] (0.9,-0.6)node[leg,right]{4}--(0,0.3);
\draw[exch] (0,0.3)--node[leg,left]{$J$}(0,-0.3);
\node[vtx] at (0,0.3){}; \node[vtx] at (0,-0.3){};
\node[term] at (0.1,-1.1){$I_J(23|14)$};
\end{scope}
\end{tikzpicture}
\caption{Terms of Eq.~\eqref{eq:general}. Solid lines are the tides and the dashed line is the response. The first diagram is the contact term, from the products of the three linear fields. In the others the quadratic field of multipole $J$ (thick line) sourced by two of the tides multiplies the third, and $J$ is summed over.}
\label{fig:diagrams}
\end{figure}
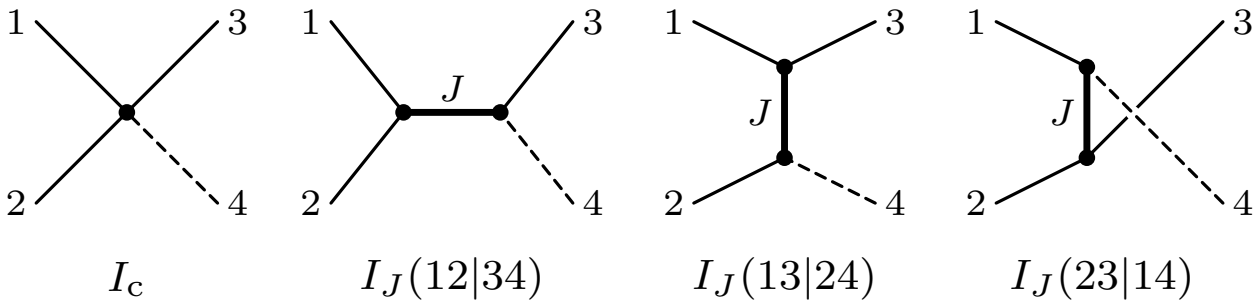

Equation~\eqref{eq:I} can be evaluated for general multipoles. For tides $Y_i=Y_{\ell_im_i}$, $i=1,2,3$, with independent amplitudes and a response along $Y_{\ell_4m_4}$, the term of $I_{\ell_4}$ linear in each amplitude is (see Fig.~\ref{fig:diagrams} and App.~\ref{app:general})
\begin{align}\label{eq:general}
I_{\ell_4}={}&(-1)^{m_4}\Big\{\Pi_{\rm c}\,I_{\rm c}+\sum_J\big[\Pi_J(12|34)\,I_J(12|34)\\
&+\Pi_J(13|24)\,I_J(13|24)+\Pi_J(23|14)\,I_J(23|14)\big]\Big\},
\nonumber
\end{align}
with $Y_4=Y_{\ell_4,-m_4}$ and $\Pi_{\rm c}=\int Y_1Y_2Y_3Y_4\,d\Omega$. The first term comes from the products of the three linear fields. In the others, the quadratic field of multipole $J$ sourced by two of the tides multiplies the third. $\Pi_J(ij|kl)$ is the overlap of the two pairs of harmonics in the multipole $J$, Eq.~\eqref{eq:Pi}, and $I_{\rm c}$ and $I_J$ are radial integrals that depend only on the multipoles. When the quadratic field is polar ($\ell_1+\ell_2+J$ even),
\begin{equation}\label{eq:exchange}
I_J(12|34)=\sum_n\frac{s_n(12)\,s_n(34)}{N_n\,[n(n+1)-J(J+1)]}+\dots,
\end{equation}
where $s_n(ij)$ is the projection on $T_n$ of the source of the quadratic field of the pair, $N_n=\int_{-1}^1T_n^2\,dx$, and $n$ takes a finite set of values. The dots, the axial $I_J$ and $I_{\rm c}$ are integrals over $|x|\le1$ of polynomials built from the four $T_{\ell_i}$, Eqs.~\eqref{eq:IJ}--\eqref{eq:Ic}.

$I_{\ell_4}$ is linear in each of the four harmonics, so Eq.~\eqref{eq:general} determines the quartic Lagrangian for general $\vec\ell$. The angular factors of the pairing $(13|24)$ are combinations of those of $(12|34)$,
\begin{equation}\label{eq:crossing}
\Pi_{J'}(13|24)=\sum_JX_{J'J}(13|24)\,\Pi_J(12|34),
\end{equation}
and likewise for $(23|14)$. The crossing kernels $X_{J'J}$ are built from $6j$ symbols, Eq.~\eqref{eq:X}. The terms of $\mathcal L_{\rm tidal}$ with multipoles $\vec\ell$ are then
\begin{equation}\label{eq:Lchannel}
\begin{split}
\mathcal L_{\rm tidal}=M^{|\vec\ell|+1}\sum_J\kappa^{(12|34)}_J\,&\big((\partial E)_{\ell_1}\!\otimes(\partial E)_{\ell_2}\big)_J\\
&\cdot\big((\partial E)_{\ell_3}\!\otimes(\partial E)_{\ell_4}\big)_J ,
\end{split}
\end{equation}
where the product of two spin-$J$ channels is $\Pi_J(12|34)$ with each $Y_i$ replaced by the angular profile $E_{i_1\cdots i_{\ell_i}}n^{i_1}\cdots n^{i_{\ell_i}}/\ell_i!$ of the tide of multipole $\ell_i$. These products are defined for general $\vec\ell$. For distinct multipoles they are a basis of the operators, with one product for each multipole $J$ common to $(\partial E)_{\ell_1}\!\otimes(\partial E)_{\ell_2}$ and $(\partial E)_{\ell_3}\!\otimes(\partial E)_{\ell_4}$. Their couplings are
\begin{align}\label{eq:channel}
&\kappa^{(12|34)}_J=\frac{1}{8\pi}\Big\{I_{\rm c} + I_J(12|34) \\ &+\sum_{J'}\big[X_{J'J}(13|24)\,I_{J'}(13|24)+X_{J'J}(23|14)\,I_{J'}(23|14)\big]\Big\}, \nonumber
\end{align}
where $I_{\rm c}$ is omitted for axial $J$. A multipole that appears two, three or four times in $\vec\ell$ divides the right side by $2!$, $3!$ or $4!$. When multipoles repeat, the products with an axial pair of equal multipoles vanish, and the others can be linearly dependent, as for $(2,2,3,3)$ in the pairing $(13|24)$. Only $\mathcal L_{\rm tidal}$ is then fixed, and Eq.~\eqref{eq:channel} gives one way to write it.

In general Eq.~\eqref{eq:channel} is a finite sum of closed-form quadruple-Gegenbauer integrals, which we implement in an ancillary file. For the family $(2,2,\ell,\ell+2)$ it can be evaluated with $\ell$ kept symbolic, Eq.~\eqref{eq:familybraces}. The coupling of the axial channel $J=3$ vanishes, and those of the polar channels $J=2,4$ satisfy
\begin{equation}\label{eq:familyratio}
\kappa^{(12|34)}_2=-\frac{3\,\ell(\ell+3)}{(2\ell-1)(2\ell+7)}\,\kappa^{(12|34)}_4 .
\end{equation}

In the operator bases of App.~\ref{app:operators}, each coupling follows from the obstruction integrals of a few tides. Further tides and the vanishing axisymmetric response~\cite{Gurlebeck:2015xpa,Poisson:2021yau,Combaluzier-Szteinsznaider:2024sgb,Kehagias:2024rtz} serve as checks. The results through 15PN are collected in Table~\ref{tab:couplings}. The single $(2,2,2,2)$, $(2,2,2,4)$ and $(2,2,2,6)$ couplings vanish, as axisymmetry already implies. The leading nonzero ones are those of the three operators
\begin{align}
O_1&=E_{ab}E_{ab}E_{ijk}E_{ijk},\qquad O_2=E_{ab}E_{bc}E_{aij}E_{cij},\nonumber\\
O_3&=E_{ab}E_{cd}E_{abi}E_{cdi},\label{eq:O2233}
\end{align}
of two quadrupoles and two octupoles,
\begin{equation}\label{eq:k2233}
\kappa^{(2233)}_i=\frac{16}{1002375}\,(13,\,-15,\,-10).
\end{equation}
The previous example probes only $O_2$, and Eq.~\eqref{eq:ub} gives $\kappa^{(2233)}_2$. We recover both octupolar couplings of Ref.~\cite{Bucciotti:2026ydb}, $k_{a,b}=24\,\kappa^{(3333)}_{1,2}$ in its normalization, including $k_a$, which was obtained there by imposing axisymmetric vanishing.
The couplings for the family $(2,2,\ell,\ell+2)$ are given in Eq.~\eqref{eq:familykappa}.

\begin{table}[t]
\caption{\label{tab:couplings}Non-vanishing electric cubic Love numbers through 15PN, ${\kappa_i:=\kappa^{(\vec\ell)}_i}$ in the operator bases of App.~\ref{app:operators}. $R_{\rm nat}/M$, Eq.~\eqref{eq:khat}, is for the first tide of each block of Table~\ref{tab:resp}.}
\begin{ruledtabular}
\begin{tabular}{cccc}
$\vec\ell$ & PN & couplings & $R_{\rm nat}/M$\\\hline
$(2,2,3,3)$ & 13 & $\kappa_i=\frac{16}{1002375}(13,-15,-10)$ & $0.97$\\
$(2,2,3,5)$ & 15 & $\kappa_i=\frac{128}{1290056625}(-4,5)$ & $0.71$\\
$(2,2,4,4)$ & 15 & $\kappa_i=\frac{32}{430018875}(35,-66,-10)$ & $0.89$\\
$(2,3,3,4)$ & 15 & $\kappa_i=\frac{64}{1003377375}(-25,-60,24)$ & $0.85$\\
$(3,3,3,3)$ & 15 & $\kappa_i=\big(-\frac{2}{7239375},\frac{4}{868725}\big)$ & $0.97$
\end{tabular}
\end{ruledtabular}
\end{table}

\paragraph*{\textbf{\textup{Size of the couplings.}}---}
The magnitude of $\kappa$ depends on the normalizations of the tidal moments and of the operators. A convention-independent measure is the radius $R_{\rm nat}$ at which the response equals the applied cubic product. For a tide $\phi_p+\phi_q$, with $\phi_p=p(R/M)^{\ell_p}Y_{\ell_pm_p}$ and $\phi_q=q(R/M)^{\ell_q}Y_{\ell_qm_q}$, let $\hat k$ be the ratio of the response to the applied product $\phi_p^2\phi_q$ along $Y_{\rm out}=Y_{\ell,2m_p+m_q}$ at $R=M$. We can define
\begin{equation}\label{eq:khat}
R_{\rm nat}=M|\hat k|^{1/(|\vec\ell|+1)},
\end{equation}
which is independent of $p$, $q$ and of all normalizations (see App.~\ref{app:operators}). For all nonzero couplings through 15PN, $0.71\le R_{\rm nat}/M\le0.97$ (Table~\ref{tab:couplings}), and other tides give values of the same order: the couplings are thus of natural~size.

\paragraph*{\textbf{\textup{Structure of the couplings.}}---}
Individual signs in Eq.~\eqref{eq:k2233} depend on the operator basis; the quartic tidal Lagrangian $\mathcal L_{\rm tidal}=M^{|\vec\ell|+1}\sum_i\kappa_iO_i(E)$, however, does not. For $(2,2,3,3)$ it is a perfect square,
\begin{equation}\label{eq:square}
\mathcal L_{\rm tidal}=\frac{448}{1002375}\,M^{11}\,\mathcal M_{abcd}\mathcal M_{abcd},
\end{equation}
where $\mathcal M_{abcd}=\epsilon_{ij\langle a}E_{b|i|}E_{cd\rangle j}$, with the brackets acting on $abcd$ only. We call $\mathcal M_{abcd}$ the \emph{misalignment tensor} of the quadrupolar and octupolar tides: it is their cross product, the parity-odd $\ell=4$ channel of $E_{ab}\otimes E_{ijk}$. 

A second term would be allowed, corresponding to the square of the $\ell=2$ cross product $\mathcal M_{ab}$. Its absence is a result of the matching computation (see App.~\ref{app:operators}). Hence tides misaligned only in the $\ell=2$ channel induce no cubic response. Moreover $\mathcal L_{\rm tidal}\ge0$ and the tidal energy is negative. This is special to $(2,2,3,3)$: the 15PN Lagrangian does not have a definite sign, so for tides with $\mathcal M_{abcd}=0$, such as purely octupolar ones, the leading tidal energy can have either sign. Unlike the linear response, constrained by causality and passivity~\cite{Apostolidis:2026mvb}, the nonlinear static response thus obeys no obvious general positivity rule.

Notice that, since the Newtonian tides of a static point-mass companion are coaxial and axisymmetric, every coupling enters the two-body dynamics only beyond its naive power-counting order $(|\vec\ell|+3)$PN. 

\paragraph*{\textbf{\textup{Conclusions.}}---}
In this \emph{Letter} we have computed the nonzero electric cubic Love numbers of Schwarzschild black holes: the three 13PN couplings~\eqref{eq:k2233} and the general quartic couplings are now determined (Table~\ref{tab:couplings} and Eq.~\eqref{eq:channel}). We have shown that they follow from a single integral of the cubic source over the black-hole interior. Their analytic expression has an interesting structure with $s,t,u$-channels with a factorized form, plus contact terms. Our explicit computation confirms that the axisymmetric response vanishes, as argued in \cite{Combaluzier-Szteinsznaider:2024sgb,Kehagias:2024rtz}. The leading quartic tidal Lagrangian is the square of the misalignment tensor~\eqref{eq:square}, a structure that does not persist at 15PN. The nonzero response is compatible with the spurionic symmetry: the boundary condition, regularity at $R=|M|/2$, is mapped to itself, but it depends on $M$ through $\sgn(M)$. So only the running is controlled by the symmetry. Interestingly, horizon regularity ties the response to the logarithm generated by the minimal point mass, Eq.~\eqref{eq:loglove}.

Several extensions and generalizations of our work are natural, e.g., magnetic Love numbers, which require stationary perturbations and the full symmetry of Ref.~\cite{Parra-Martinez:2025bcu}; and fourth order in the tide, where the cubic solution is no longer covariant and Eq.~\eqref{eq:ubgen} must be generalized. Whether the missing $\ell=2$ channel and positivity properties of the leading coupling reflect a structural property remains an interesting open question.

\emph{Note added:} After this paper was completed Ref.~\cite{Zhang:2026uuv} appeared, which also computes the leading 13PN tides. Our results are presented in a different operator basis, but we find full agreement upon mapping (see App.~\ref{app:operators}).

\textbf{Acknowledgements.}
We thank Bruno Bucciotti and Filippo Vernizzi for discussions. The work of J.P.-M. is supported by the European Research Council (ERC) under the European Union's Horizon 2020 research and innovation programme, grant agreement ERC-StG-101221094 GravitaS. Assistance on many details was provided by various AI models. 

\bibliographystyle{utphys}
\bibliography{refs.bib}

\clearpage
\onecolumngrid
\begin{center}
\textbf{\large Appendices}
\end{center}

\appendix
\newcommand{\appsection}[2]{\refstepcounter{section}\section*{\thesection. #1}\label{#2}}
\counterwithin*{equation}{section}\renewcommand{\theequation}{\thesection\arabic{equation}}\renewcommand{\theHequation}{\thesection\arabic{equation}}
Appendix~\ref{app:gauge} gives the field equations in our gauge, including the quadratic $\ell=0,1$ sectors; App.~\ref{app:decaying} derives the horizon-regular solution and the decaying term used in the main text; App.~\ref{app:explicit} gives the explicit solutions for the example and for the octupolar tide; App.~\ref{app:operators} lists the quartic operators and the matching data; and App.~\ref{app:general} derives the general formula.

\appsection{Field equations and gauge}{app:gauge}

This appendix gives the equations that we solve order by order in the tide, the gauge in which we solve them, and the quadratic $\ell=0$ and $\ell=1$ sectors, where the gauge needs separate treatment.

\emph{Conventions.} The metric is $ds^2=-e^{2\phi}dt^2+e^{-2\phi}\gamma_{ij}\,dx^idx^j$, and the vacuum equations are $\Delta_\gamma\phi=0$ and $R_{ij}[\gamma]=2\,\partial_i\phi\,\partial_j\phi$. Around the background $e^{2\bar\phi}=(x-1)/(x+1)$, $\bar\gamma=M^2[dx^2+(x^2-1)\,d\Omega^2]$, we expand $\phi=\bar\phi+\sum_{n\ge1}\varepsilon^n\phi^{(n)}$, and likewise the metric functions $H_2$, $K$ and $h_1$ defined below. The coordinates are $(x,\theta^A)$, with $\theta^A=(\theta,\varphi)$. On the unit sphere, $\Omega_{AB}$ is the metric, which raises and lowers the indices $A,B,\dots$, $D_A$ is the covariant derivative, $D^2=D^AD_A$, and $\epsilon_{AB}$ is the volume form, with $\epsilon_{\theta\varphi}=\sin\theta$. A field $f$ is expanded as $f=\sum_{\ell m}f_{\ell m}(x)\,Y_{\ell m}$ in orthonormal spherical harmonics with the Condon--Shortley phase, so that $f_{\ell m}=\int Y^*_{\ell m}f\,d\Omega$. Primes denote $d/dx$, $L=\ell(\ell+1)$, and at a given order $n$ we write $\phi_{\ell m}$ for $\phi^{(n)}_{\ell m}$, and similarly for the other fields. A gauge transformation $x^i\to x^i-\xi^i$ changes $\gamma_{ij}$ by $\xi^k\partial_k\gamma_{ij}+\gamma_{kj}\partial_i\xi^k+\gamma_{ik}\partial_j\xi^k$ and $\phi$ by $\xi^k\partial_k\phi$, which on the background is $\xi^x/(x^2-1)$.

\emph{Gauge.} We impose on $\gamma_{ij}$, order by order, the conditions of Eq.~\eqref{eq:RW},
\begin{equation*}
\tfrac{1}{M^2}\,\gamma_{ij}dx^idx^j=(1+H_2)\,dx^2-2\epsilon_A{}^{C}\partial_Ch_1\,dx\,d\theta^A+(x^2-1)(1+K)\,d\Omega^2 :
\end{equation*}
the mixed components $\gamma_{xA}=-M^2\epsilon_A{}^C\partial_Ch_1$ are purely axial, and the angular components $\gamma_{AB}=M^2(x^2-1)(1+K)\,\Omega_{AB}$ have no trace-free part. For $\ell\ge2$ these are three conditions on the three functions of a spatial gauge vector, one radial, one polar and one axial angular, and they fix the gauge completely. For $\ell=0,1$ a residual freedom remains, which we fix at the end of this appendix. We impose the conditions on $\gamma_{ij}$, rather than on the spatial metric $g_{ij}=e^{-2\phi}\gamma_{ij}$, because Eq.~\eqref{eq:spurion} leaves $\gamma_{ij}$ unchanged: the conditions are then preserved by the symmetry, and $\phi$ transforms linearly.

\emph{Relation to Regge--Wheeler gauge.} Standard RW gauge imposes the same conditions on $g_{ij}$~\cite{Iteanu:2024dvx,Bucciotti:2026ydb}. The angular conditions are equivalent, since multiplying $\gamma_{AB}$ by the scalar $e^{-2\phi}$ generates no trace-free part. The mixed ones are not: an axial vector multiplied by the angle-dependent factor $e^{-2(\phi-\bar\phi)}$ acquires a polar part. At order $n$ the two gauges therefore differ by a polar $g_{xA}$ built from lower-order $\phi$ and lower-order axial fields $h_1^{(n')}$, $n'<n$, i.e.\ by a gauge transformation generated by covariant lower-order fields. They coincide through cubic order when the linear and quadratic axial fields vanish, as for the octupolar tide of App.~\ref{app:explicit}, but not for the $(2,2,3,3)$ example. The agreement with Ref.~\cite{Bucciotti:2026ydb} for the octupolar tide is therefore a check of the computation in the same gauge, with different variables ($\phi$ here, $A=e^{2(\phi-\bar\phi)}-1$ there); gauge independence is discussed in App.~\ref{app:decaying}.

\emph{Projected equations.} We write the field equations as $\mathcal G=0$ and $\mathcal G_{ij}=0$, with $\mathcal G:=\Delta_\gamma\phi$ and $\mathcal G_{ij}:=R_{ij}[\gamma]-2\,\partial_i\phi\,\partial_j\phi$, in components in the coordinates $(x,\theta^A)$ and in units $M=1$. At order $\varepsilon^n$ each equation is linear in the order-$n$ fields $(\phi,H_2,K,h_1)$, plus a remainder that contains only lower orders: the equation evaluated on the lower-order fields, with the order-$n$ fields set to zero. On the sphere, $\mathcal G$ and $\mathcal G_{xx}$ are scalars, $\mathcal G_{xA}$ is a vector, with a polar and an axial part, and $\mathcal G_{AB}$ is a symmetric tensor, with a trace, a polar trace-free part and an axial trace-free part. The seven scalars
\begin{equation}\label{eq:scalars}
\mathcal G,\quad \mathcal G_{xx},\quad D^A\mathcal G_{xA},\quad \epsilon^{AB}D_A\mathcal G_{xB},\quad \Omega^{AB}\mathcal G_{AB},\quad D^AD^B\mathcal G_{AB}-\tfrac12D^2\big(\Omega^{AB}\mathcal G_{AB}\big),\quad \epsilon^{AB}D_AD^C\mathcal G_{CB}
\end{equation}
isolate these parts. We call $\Sigma^\Delta$, $\Sigma^{xx}$, $\Sigma^{xA}$, $\Sigma^{\rm curl}$, $\Sigma^{\rm tr}$, $\Sigma^{\rm tf}$ and $\Sigma^{\rm tfa}$, in this order, the $Y_{\ell m}$ components of their remainders. Each projected equation is then its linear part plus the corresponding $\Sigma$. For $\ell\ge2$ the polar equations give
\begin{align}
H_{2,\ell m}&=\frac{4\,\Sigma^{\rm tf}}{L(L-2)},\qquad
(x^2-1)K_{\ell m}'=x\,H_{2,\ell m}-4\phi_{\ell m}-\frac2L(x^2-1)\,\Sigma^{xA},\label{eq:HK}\\
S_\ell&=\frac{H_{2,\ell m}'}2-\frac{x\,H_{2,\ell m}}{x^2-1}+\frac2L\,\Sigma^{xA}-(x^2-1)\,\Sigma^\Delta .\label{eq:Sl}
\end{align}
The expression for $H_{2,\ell m}$ is the polar trace-free angular equation and the one for $K'_{\ell m}$ is the polar $xA$ equation. The $\Delta_\gamma$ equation, with $K'_{\ell m}$ eliminated by the latter, is Eq.~\eqref{eq:master} with the source~\eqref{eq:Sl}. The trace and $xx$ equations are
\begin{align}
(L-2)\,K_{\ell m}&=4x\,K_{\ell m}'+(x^2-1)\,K_{\ell m}''-x\,H_{2,\ell m}'-\Big(\frac L2+2\Big)H_{2,\ell m}-\Sigma^{\rm tr},\label{eq:trace}\\
0&=x\,H_{2,\ell m}'-2x\,K_{\ell m}'-(x^2-1)\,K_{\ell m}''+\frac L2\,H_{2,\ell m}-4\phi_{\ell m}'+(x^2-1)\,\Sigma^{xx} .\label{eq:xx}
\end{align}
With $K'_{\ell m}$ from Eq.~\eqref{eq:HK}, the first gives $K_{\ell m}$ algebraically and the second is a check. The axial equations, from the curl and the axial trace-free parts, are
\begin{equation}\label{eq:axial}
h_{1,\ell m}=\frac{2(x^2-1)\,\Sigma^{\rm curl}}{L(L-2)},\qquad
\frac{L(L-2)}2\,h_{1,\ell m}'+\Sigma^{\rm tfa}=0,
\end{equation}
and the second is a check. Since $h_{1,\ell m}$ is obtained without integration, the axial sector has no free data and carries no response.

\emph{The perturbative chain.} At order $\varepsilon^n$, with all fields of order $n'<n$ known, we (i) evaluate $\mathcal G$ and $\mathcal G_{ij}$ on them, with the order-$n$ fields set to zero, and project the scalars~\eqref{eq:scalars} on $Y_{\ell m}$ to obtain the $\Sigma$'s; (ii) obtain $H_{2,\ell m}$ from Eq.~\eqref{eq:HK}; (iii) build $S_\ell$ from Eq.~\eqref{eq:Sl} and solve Eq.~\eqref{eq:master} for the horizon-regular $\phi_{\ell m}$, which is fixed up to a growing mode $c_\ell T_\ell$, with $T_\ell$ the polynomial solution of Eq.~\eqref{eq:TD} (App.~\ref{app:decaying}); (iv) obtain $K'_{\ell m}$ from Eq.~\eqref{eq:HK} and $K_{\ell m}$ from Eq.~\eqref{eq:trace}; (v) check Eq.~\eqref{eq:xx}; (vi) obtain $h_{1,\ell m}$ from Eq.~\eqref{eq:axial} and check its second equation. At linear order all $\Sigma$'s vanish. Then $H^{(1)}_{2,\ell m}=h^{(1)}_{1,\ell m}=0$, $\phi^{(1)}_{\ell m}\propto T_\ell$, $(x^2-1)K^{(1)\prime}_{\ell m}=-4\phi^{(1)}_{\ell m}$ and $(L-2)K^{(1)}_{\ell m}=4x\,K^{(1)\prime}_{\ell m}+(x^2-1)K^{(1)\prime\prime}_{\ell m}$. For $\phi^{(1)}=T_3Y_{31}$ this gives $K^{(1)}_{31}=\frac25-2x^2$, as in App.~\ref{app:explicit}.

\subsection*{The quadratic $\ell=0$ and $\ell=1$ sectors}

For $\ell=0,1$ there is no trace-free tensor harmonic on the sphere, so the conditions of Eq.~\eqref{eq:RW} leave a residual gauge freedom. We use it to set $K=0$, and fix what remains by requiring the fields to be polynomials in $x$. The modes excluded in this way are pure gauge; they are regular at $x=\pm1$ and in the whole exterior, and singular only at $x=0$, inside the horizon. Excluding them makes the fields regular on $[-1,1]$, as Eq.~\eqref{eq:I} requires. In this subsection $(\phi,H_2,K)$ denote the mode functions of the sector.

\emph{$\ell=1$.} A polar gauge vector $\xi^x=\alpha(x)\,Y$, $\xi^A=\beta(x)\,\Omega^{AB}\partial_BY$, with $Y=Y_{1m}$, shifts $H_2$ by $2\alpha'Y$, the polar part of $\gamma_{xA}$ by $M^2[\alpha+(x^2-1)\beta']\,\partial_AY$, and $(x^2-1)K$ by $[2x\alpha-2(x^2-1)\beta]\,Y$. Setting $K=0$ requires $\beta=x\alpha/(x^2-1)$, and the condition that $\gamma_{xA}$ remain axial then gives $x(x^2-1)\alpha'=2\alpha$, so that $\alpha=C(x^2-1)/x^2$ remains, with $C$ a constant. The projected equations are
\begin{align}
&\tfrac1{x^2-1}\big[\big((x^2-1)\phi'\big)'-2\phi-\tfrac12H_2'+K'\big]+\Sigma^\Delta=0,\qquad
\tfrac1{x^2-1}\big[(x^2-1)K'-xH_2+4\phi\big]+\Sigma^{xA}=0,\nonumber\\
&-(x^2-1)K''-4xK'+xH_2'+3H_2+\Sigma^{\rm tr}=0,
\end{align}
and the $xx$ equation is a check. With $K=0$ their only homogeneous solution is the residual gauge mode, $(\phi,H_2)=(C/x^2,\,4C/x^3)$, which the polynomial condition excludes. For example, the tides $Y_{22}+Y_{3,m'}$, $m'=-1,-2,-3$, produce a quadratic $\ell=1$ field in the $pq$ channel. For $Y_{22}+Y_{3,-1}$, along $Y_{11}$,
\begin{equation}
\phi_{11}=\tfrac{\sqrt{105}}{350\sqrt\pi}(25x^4-18x^2-3),\qquad
H_{2,11}=\tfrac{2\sqrt{105}}{175\sqrt\pi}\,x(5x^4-10x^2+9),\qquad K_{11}=0 .
\end{equation}

\emph{$\ell=0$.} The residual freedom is a radial reparametrization $\xi^x=(x^2-1)P(x)\,Y_{00}$, which shifts $(\phi,H_2,K)$ by $(P,\,2[(x^2-1)P]',\,2xP)$. We use it to make $K$ constant. The projected equations are
\begin{align}
&\tfrac1{x^2-1}\big[\big((x^2-1)\phi'\big)'-\tfrac12H_2'+K'\big]+\Sigma^\Delta=0,\qquad
\tfrac1{x^2-1}\big[-(x^2-1)K''+xH_2'-2xK'-4\phi'\big]+\Sigma^{xx}=0,\nonumber\\
&-(x^2-1)K''-4xK'+xH_2'+2H_2-2K+\Sigma^{\rm tr}=0 .
\end{align}
With $K$ constant, the homogeneous solutions are the mass shift $(\phi,H_2,K)=(0,2\delta,2\delta)$, i.e.\ $M\to M(1+\delta/\sqrt{4\pi})$; the time rescaling $\phi\to\phi+{\rm const}$; and $(C/2x,\,C/x^2,\,0)$, the gauge mode $P=C/2x$ combined with a mass shift $2\delta=-C$, which we exclude by taking $P$ polynomial. The mass shift is covariant external data. The time rescaling is the $\ell=0$ growing mode and, like $c_\ell T_\ell$, is fixed by covariance, Eq.~\eqref{eq:parity}: the quadratic $\ell=0$ field comes from two tides with the same $\ell$, so its amplitude has charge $+1$ and $\phi_{00}$ must be odd in $x$, while a constant is even. For $Y_{30}^2$,
\begin{equation}
\phi_{00}=\tfrac{1}{20\sqrt\pi}\,x(15x^4-19x^2+9),\qquad
H_{2,00}=\tfrac{1}{2\sqrt\pi}\,x^2(3x^4-8x^2+6),\qquad K_{00}=0 .
\end{equation}
The cubic obstruction integrals that use this sector are independent of $\delta$, as they must be, since the mass shift is covariant and regular at $x=\pm1$.

\appsection{The horizon-regular solution and the decaying term}{app:decaying}

At order $\varepsilon^n$, each mode $\phi_{\ell m}:=\phi^{(n)}_{\ell m}$ of $\phi^{(n)}=\sum_{\ell m}\phi^{(n)}_{\ell m}Y_{\ell m}$ obeys
\begin{equation}\tag{\ref{eq:master}}
\mathcal L_\ell\phi_{\ell m}:=\big((x^2-1)\phi_{\ell m}'\big)'-\Big(L+\frac4{x^2-1}\Big)\phi_{\ell m}=S_\ell ,
\end{equation}
with $L=\ell(\ell+1)$. This is the equation $\Delta_\gamma\phi=0$ projected on $Y_{\ell m}$, with the metric function $K'_{\ell m}$ eliminated (App.~\ref{app:gauge}). The left side is the same linear operator at every order; all nonlinearities are in the source $S_\ell$, built from the lower orders. Its homogeneous solutions are $T_\ell$, a polynomial regular at the horizon and growing as $x^\ell$, which describes an applied tide, and $D_\ell$, decaying as $x^{-\ell-1}$ and singular at $x=\pm1$, which describes a response.

\emph{The Lagrange identity.} The operator in Eq.~\eqref{eq:master} has the Sturm--Liouville form $\mathcal L_\ell y=(p\,y')'-q\,y$, with $p=x^2-1$ and $q=L+4/(x^2-1)$, so for any two functions $f$ and $g$, with ${\rm Wr}[f,g]=fg'-gf'$,
\begin{equation}\label{eq:lagrange}
\big(p\,{\rm Wr}[f,g]\big)'=\big(f\,pg'-g\,pf'\big)'=f\,\mathcal L_\ell g-g\,\mathcal L_\ell f .
\end{equation}
Hence $(x^2-1)\,{\rm Wr}[f,g]$ is constant for two homogeneous solutions; for $T_\ell$ and $D_\ell$, Eq.~\eqref{eq:TD} at large $x$ gives $-1$. For $f=T_\ell$ and $g=\phi_{\ell m}$, a solution of Eq.~\eqref{eq:master}, the identity gives
\begin{equation}\label{eq:Wdef}
W:=(x^2-1)\,{\rm Wr}[T_\ell,\phi_{\ell m}],\qquad W'=T_\ell S_\ell ,
\end{equation}
since $\mathcal L_\ell T_\ell=0$ and $\mathcal L_\ell\phi_{\ell m}=S_\ell$. In the rest of this appendix $\phi_{\ell m}$ is the horizon-regular solution, $\phi_{+,\ell m}$ of the main text and $W$ is built from it. We work order by order and assume that the lower orders are covariant polynomials; we show below that this holds up to cubic order.

\emph{$T_\ell S_\ell$ and $W$ are polynomials.} The source $S_\ell$, Eq.~\eqref{eq:Sl}, is built from the lower-order polynomials and from the background, so it is rational with poles at most at $x=\pm1$ (at cubic order such poles occur in the tides that use the quadratic $\ell=0,1$ sectors). They cancel in $T_\ell S_\ell$. Indeed, at $x=1$ horizon regularity makes $\phi_{\ell m}$, and hence $W$ and $W'=T_\ell S_\ell$, analytic, with $W(1)=0$. At $x=-1$ parity implies the same: since the lower orders are covariant, $S_\ell(-x)=-\sigma S_\ell(x)$ and, with $T_\ell(-x)=(-1)^\ell T_\ell(x)$, we have $T_\ell S_\ell(-x)=-\sigma(-1)^\ell\,T_\ell S_\ell(x)$; in particular, $I_\ell=0$ unless $T_\ell$ is covariant, $T_\ell(-x)=-\sigma T_\ell(x)$. It follows that $T_\ell S_\ell$ is a polynomial, and
\begin{equation}\label{eq:Wpoly}
W(x)=\int_1^xT_\ell S_\ell\,dx',\qquad W(-1)=-I_\ell ,
\end{equation}
where we used that $W(1)=0$.
Being a polynomial, $W$ keeps this form when $\phi_{\ell m}$ is continued past $x=-1$. 

\emph{The decaying term.} Continue $\phi_{\ell m}$ to $x<-1$. Since the lower orders are covariant, $\phi^{\rm b}_{\ell m}=\frac12[\phi_{\ell m}(x)+\sigma\phi_{\ell m}(-x)]$ solves the homogeneous equation, so $\phi^{\rm b}_{\ell m}=a\,T_\ell+b\,D_\ell$. Its Wronskian with $T_\ell$ can be computed in two ways. From this form, with $(x^2-1)\,{\rm Wr}[T_\ell,D_\ell]=-1$, it is the constant $-b$; the growing mode drops out. From the definition of $\phi^{\rm b}_{\ell m}$, with $T_\ell(-x)=(-1)^\ell T_\ell(x)$, it is a combination of $W(x)$ and $W(-x)$:
\begin{equation}\label{eq:Wb}
-b=(x^2-1)\,{\rm Wr}[T_\ell,\phi^{\rm b}_{\ell m}]=\tfrac12\big[W(x)-\sigma(-1)^\ell\,W(-x)\big].
\end{equation}
By Eq.~\eqref{eq:Wpoly} the right side is a polynomial, so the identity holds for all $x$. At $x=-1$ the second term vanishes, since $W(1)=0$, and $W(-1)=-I_\ell$ gives $b=I_\ell/2$, so that
\begin{equation}
\phi^{\rm b}_{\ell m}=\frac{I_\ell}{2}\,D_\ell+a\,T_\ell .
\end{equation}
From $D_\ell=x^{-\ell-1}/(2\ell+1)+\dots$, we obtain $k=I_\ell/[2(2\ell+1)]$. When $I_\ell\neq0$, $T_\ell$ is itself covariant, so a growing mode fixed at large $x$ cancels in $\phi^{\rm b}_{\ell m}$, and $a$ comes only from the branch used to continue $\phi_{\ell m}$ past $x=-1$.

\emph{The lower orders are polynomials.} At linear order $\phi^{(1)}_{\ell m}\propto T_\ell$, $H^{(1)}_{2,\ell m}=0$, and $K^{(1)\prime}_{\ell m}=-4\phi^{(1)}_{\ell m}/(x^2-1)$, Eq.~\eqref{eq:HK}, is a polynomial since $T_\ell\propto(x^2-1)P_\ell''$. At quadratic order, for tides $\ell_1$ and $\ell_2$, $\sigma=(-1)^{\ell_1+\ell_2}$ and $\ell\equiv\ell_1+\ell_2$ (mod 2), so $T_\ell(-x)=\sigma T_\ell(x)$ is not covariant: $T_\ell S_\ell$ is odd, $I_\ell=0$, and $\phi^{\rm b}_{\ell m}=a\,T_\ell$. Adding a growing mode $c_\ell T_\ell$ shifts $a$ by $c_\ell$; the choice $c_\ell=-a$ makes $\phi_{\ell m}$ covariant, and it is the only one, since $T_\ell$ itself is not covariant. The covariant solution solves linear ODEs with rational coefficients, since the background enters only through $\partial_x\bar\phi=1/(x^2-1)$ and the polynomial metric~\eqref{eq:bg}. These ODEs are singular only at $x=\pm1$ and, in the $\ell=0,1$ sectors with the gauge $K=0$, also at $x=0$. The solution is analytic at $x=1$ by horizon regularity, at $x=-1$ by Eq.~\eqref{eq:parity}, and at $x=0$ once the residual freedom is fixed as in App.~\ref{app:gauge}. It is therefore analytic at every finite $x$, and since it grows at most polynomially at large $x$, it is a polynomial. The same argument applies in standard RW gauge, where the conditions of Eq.~\eqref{eq:RW} are imposed on the spatial metric $g_{ij}=e^{-2\phi}\gamma_{ij}$ instead of $\gamma_{ij}$.

\emph{Growing modes at quadratic order.} The quadratic solution is fixed only up to $c_\ell T_\ell$, an applied $\ell$-tide of amplitude $c_\ell\varepsilon^2$ with its linear $H_2$ and $K$. Shifting $c_\ell$ by $\delta c_\ell$ changes the cubic solution, to first order, by the horizon-regular quadratic solution bilinear in the tides $\phi^{(1)}$ and $\delta c_\ell\varepsilon^2T_\ell$. Since quadratic Love numbers vanish for arbitrary multipoles~\cite{Riva:2023rcm,Iteanu:2024dvx}, the minimal point mass with the same shifted external data reproduces this change and the Wilson coefficients are unchanged. The choice does affect the spurion bookkeeping: $\delta c_\ell\varepsilon^2$, a product of two tides, has charge $-\sigma_\ell$, opposite to that of an applied $\ell$-tide. So for a non-covariant choice the point-mass field itself is not covariant, $I_\ell$ changes and $\phi^{\rm b}_{\ell m}$ no longer isolates the Love numbers. The covariant choice, unique as shown above, is the one for which $\phi^{\rm b}_{\ell m}$ is entirely due to $S^{(3)}_{\rm Love}$. The prescription of Ref.~\cite{Iteanu:2024dvx}, which integrates from the horizon and drops the growing piece, is natural for quadratic Love numbers but differs from the covariant choice by a nonzero $c_\ell T_\ell$. With this prescription and a quadrupolar tide, our computations reproduce the $E^+E^+$ parts of Eqs.~(3.27)--(3.29) and (3.31)--(3.33) of Ref.~\cite{Iteanu:2024dvx}.

\emph{Gauge independence.} Unlike $I_\ell$, which integrates over $|x|\le1$, $\phi^{\rm b}_{\ell m}$ involves only $|x|\ge1$. Consider a static spatial diffeomorphism $x^i\to x^i-\xi^i$ whose generator is built from covariant lower-order fields, including the residual ones of App.~\ref{app:gauge} that are singular at $x=0$. It shifts $\phi_{\ell m}$ by $f=\xi^x_{\ell m}/(x^2-1)$ plus terms built from lower orders, a covariant term, $f(-x)=-\sigma f(x)$, which cancels in $\phi^{\rm b}_{\ell m}$, and since the generator is smooth at $x=1$, it preserves horizon regularity. Hence $\phi^{\rm b}_{\ell m}$, and with it the Wilson coefficients, is the same in all gauges of this class, which includes standard RW gauge (App.~\ref{app:gauge}). Eq.~\eqref{eq:I} instead requires regularity for $|x|<1$, which holds in our gauge, where the residual $\ell=0,1$ freedom is fixed polynomially.

\emph{The logarithm.} Since $Q^2_\ell$ is $\frac12P^2_\ell\log\frac{x+1}{x-1}$ plus a rational function, $D_\ell=\frac{d_\ell}2T_\ell\log\frac{x+1}{x-1}+q_\ell$, with $q_\ell$ rational and $d_\ell$ given in Eq.~\eqref{eq:loglove}. For $|x|<1$, Eq.~\eqref{eq:ubgen} gives, up to a multiple of $T_\ell$,
\begin{equation*}
\phi_{\ell m}(x)=-\sigma\phi_{\ell m}(-x)+I_\ell D_\ell(x).
\end{equation*}
Near $x=-1$ the first term is analytic, since $\phi_{\ell m}$ is analytic at $x=1$. Hence the only logarithm of $\phi_{\ell m}$ is that of $I_\ell D_\ell$ at $x=-1$:
\begin{equation}\label{eq:logform}
\phi_{\ell m}=\alpha_\ell\,T_\ell\log(x+1)+\mathcal R(x),\qquad \alpha_\ell=\frac{d_\ell I_\ell}2,
\end{equation}
with $\mathcal R$ rational. There is no $\log(x-1)$, and with $k=I_\ell/[2(2\ell+1)]$ this gives Eq.~\eqref{eq:loglove}.

\emph{The logarithm in the point particle EFT.} The logarithmic term $\mathcal E^3M^jR^{\ell}\log R$, where $j=|\vec\ell|-2\ell$ is even, has an analytic dependence on $M$. It is therefore generated by the minimal point mass coupling alone. The tidal operators of the worldline action cannot produce it: those for the linear and quadratic responses have vanishing coefficients for the black hole, and the quartic ones of Eq.~\eqref{eq:Stidal} contribute only decaying terms, $\propto R^{-\ell-1}$. In dimensional regularization it appears as a pole cancelled by a counterterm in the growing mode, as also discussed in~\cite{Bucciotti:2026ydb}. Since $\log(x+1)$ is $\log(R/M)$ plus a series in $M/R$, matching $\alpha_\ell T_\ell\log(R/M)=\alpha_\ell T_\ell[\log(R/\mu)+\log(\mu/M)]$ places $\log(\mu/M)$ in the renormalized cubic tide. Computing $\alpha_\ell$ from the point mass, and hence $k$ from Eq.~\eqref{eq:loglove}, requires the cubic point-mass field to $O(M^j)$, in a gauge common with the black hole.

\appsection{Explicit solutions}{app:explicit}

This appendix lists the lower-order fields of the example of the main text and of the octupolar tide of Ref.~\cite{Bucciotti:2026ydb}, from which the obstruction integrals and the decaying terms can be checked directly. Mode functions are components along the orthonormal harmonics $Y_{\ell m}$, as in App.~\ref{app:gauge}, and $T_\ell$ and $D_\ell$ are the solutions~\eqref{eq:TD}. All fields below satisfy every projected equation of App.~\ref{app:gauge}, including those that serve as checks.

\emph{The $(2,2,3,3)$ example.} The linear tide is Eq.~\eqref{eq:tide}, $\phi^{(1)}=p\,T_2Y_{21}+q\,T_3Y_{31}$, with $K^{(1)}_{21}=-4x$, $K^{(1)}_{31}=\frac25-2x^2$ and $H^{(1)}_2=h^{(1)}_1=0$. The quadratic fields have $m=2$. The $p^2$ terms are polar, with $\ell=2,4$, and the $pq$ terms are polar with $\ell=3,5$ and axial with $\ell=2,4$. As coefficients of $p^2$ or $pq$ along $Y_{\ell2}$, the covariant horizon-regular solution is
\begin{align}
p^2,\ \ell=2:&\quad \phi^{(2)}_{22}=\tfrac{5\sqrt{30}}{14\sqrt\pi}T_3,\quad H^{(2)}_{2,22}=-\tfrac{3\sqrt{30}}{7\sqrt\pi}(x^2-1)^2,\quad
K^{(2)}_{22}=-\tfrac{\sqrt{30}}{28\sqrt\pi}(5x^4-6x^2-15),\nonumber\\
p^2,\ \ell=4:&\quad \phi^{(2)}_{42}=-\tfrac{13\sqrt{10}}{21\sqrt\pi}T_3,\quad H^{(2)}_{2,42}=-\tfrac{4\sqrt{10}}{21\sqrt\pi}(x^2-1)^2,\quad
K^{(2)}_{42}=-\tfrac{2\sqrt{10}}{189\sqrt\pi}(18x^4-261x^2+23),\nonumber\\
pq,\ \ell=3:&\quad \phi^{(2)}_{32}=\tfrac{\sqrt3}{30\sqrt\pi}(x^2-1)(50x^2-13),\quad H^{(2)}_{2,32}=-\tfrac{\sqrt3}{\sqrt\pi}x(x^2-1)^2,\quad
K^{(2)}_{32}=-\tfrac{\sqrt3}{10\sqrt\pi}x(5x^4-13),\nonumber\\
pq,\ \ell=5:&\quad \phi^{(2)}_{52}=-\tfrac{\sqrt{33}}{66\sqrt\pi}(x^2-1)(43x^2-5),\quad H^{(2)}_{2,52}=-\tfrac{2\sqrt{33}}{11\sqrt\pi}x(x^2-1)^2,\quad
K^{(2)}_{52}=-\tfrac{2\sqrt{33}}{11\sqrt\pi}x(x^4-10x^2+3),\nonumber\\
pq,\ \text{axial}:&\quad h^{(2)}_{1,22}=\tfrac{i\sqrt{21}}{14\sqrt\pi}(x^2-1)^3,\quad h^{(2)}_{1,42}=\tfrac{i\sqrt{7}}{252\sqrt\pi}(x^2-1)^3,
\end{align}
where the factor $i$ in the axial fields comes from the complex tide. At cubic order we need only the $p^2q$ component along $Y_{33}$. Its source $S_3$ is Eq.~\eqref{eq:S3main}, and the metric function $H_2$ and the rational part $\mathcal R$ of the solution~\eqref{eq:u3} are
\begin{align}
H^{(3)}_{2,33}&=\frac{\sqrt{15}}{1980\pi}(x^2-1)^2(3773x^2+757),\nonumber\\
\mathcal R(x)&=-\frac{7\sqrt{15}\,(x-1)}{11880\pi\,(x+1)}\big(45x^7+90x^6-2236x^5-4562x^4-4562x^3-4322x^2-1897x+128\big).
\end{align}
These give Eqs.~\eqref{eq:Ivalue}--\eqref{eq:ub}.

\emph{The octupolar tide.} Reference~\cite{Bucciotti:2026ydb} considers the tide
\begin{equation}\label{eq:tideoct}
\phi^{(1)}=T_3Y_{31},\qquad K^{(1)}_{31}=\tfrac25-2x^2,\qquad H^{(1)}_{2,31}=0 ,
\end{equation}
with amplitude $\varepsilon$. The quadratic fields have $m=2$ and are polar, with $\ell=2,4,6$; there is no axial part, since the antisymmetric product of a harmonic with itself vanishes. As coefficients of $\varepsilon^2$ along $Y_{\ell2}$, the covariant horizon-regular solution is
\begin{align}\label{eq:u2}
\ell=2:&\quad \phi^{(2)}_{22}=\tfrac{\sqrt{30}}{300\sqrt\pi}T_3(15x^2+19),\quad
H^{(2)}_{2,22}=-\tfrac{4\sqrt{30}}{5\sqrt\pi}x^2(x^2-1)^2,\nonumber\\
&\quad K^{(2)}_{22}=-\tfrac{\sqrt{30}}{1500\sqrt\pi}(300x^6-625x^4+370x^2-197),\nonumber\\
\ell=4:&\quad \phi^{(2)}_{42}=\tfrac{\sqrt{10}}{165\sqrt\pi}T_3(55x^2-26),\quad
H^{(2)}_{2,42}=-\tfrac{8\sqrt{10}}{33\sqrt\pi}x^2(x^2-1)^2,\nonumber\\
&\quad K^{(2)}_{42}=-\tfrac{\sqrt{10}}{1485\sqrt\pi}(195x^6-135x^4-225x^2+13),\nonumber\\
\ell=6:&\quad \phi^{(2)}_{62}=-\tfrac{\sqrt{1365}}{4290\sqrt\pi}T_3(165x^2-49),\quad
H^{(2)}_{2,62}=-\tfrac{2\sqrt{1365}}{143\sqrt\pi}x^2(x^2-1)^2,\nonumber\\
&\quad K^{(2)}_{62}=-\tfrac{2\sqrt{1365}}{10725\sqrt\pi}(75x^6-475x^4+235x^2-17).
\end{align}
At cubic order the components are polar, with $\ell=3,5,7,9$. Along $Y_{33}$, the source of Eq.~\eqref{eq:master} and the metric function $H_2$ are
\begin{equation}\label{eq:S3oct}
S^{\rm oct}_3=\tfrac{7\sqrt{15}}{21450\pi}\,T_3\big(8970x^6+14860x^4-15667x^2+4199\big),\qquad
H^{(3)}_{2,33}=-\tfrac{7\sqrt{15}}{7150\pi}\,x^2(x^2-1)^2(735x^2-533).
\end{equation}
The obstruction integral and the horizon-regular solution are then
\begin{equation}\label{eq:Ioct}
I^{\rm oct}_3=\frac{3136\sqrt{15}}{32175\pi},\qquad
\phi^{(3)}_{+,33}=\alpha^{\rm oct}_3T_3\log(x+1)+\mathcal R^{\rm oct}(x),\qquad
\alpha^{\rm oct}_3=\frac{15}{16}I^{\rm oct}_3=\frac{196\sqrt{15}}{2145\pi},
\end{equation}
up to a multiple of $T_3$, with
\begin{equation}
\mathcal R^{\rm oct}(x)=\frac{7\sqrt{15}\,(x-1)}{128700\pi\,(x+1)}\big(690x^9+1380x^8+3375x^7+5370x^6
+446x^5-4478x^4-4478x^3-6158x^2-4927x-896\big).
\end{equation}
As in the example, the solution is analytic at $x=1$ and, for $x>1$, obeys $\phi^{(3)}_{+,33}(x)+\phi^{(3)}_{+,33}(-x)=I^{\rm oct}_3D_3-i\pi\alpha^{\rm oct}_3T_3$. The amplitude $\varepsilon^3$ has charge $\sigma_3^3=1$, so Eq.~\eqref{eq:ubgen} gives
\begin{equation}\label{eq:uboct}
\phi^{\rm b}_{33}-a\,T_3=\frac{I^{\rm oct}_3}2\,D_3=\frac{224\sqrt{15}}{32175\pi}\,x^{-4}+O(x^{-6}).
\end{equation}

\emph{Comparison with Ref.~\cite{Bucciotti:2026ydb}.} Reference~\cite{Bucciotti:2026ydb} uses our $\phi$, which it calls $U$, together with the metric function $A$ defined by $e^{2\phi}=f(1+A)$, $f=1-2M/r$, so that $A=e^{2(\phi-\bar\phi)}-1$. Its harmonics are not normalized; for instance,
\begin{equation*}
Y^{\rm B}_{31}=\sin\theta\,(5\cos^2\theta-1)\,e^{i\varphi}=-\tfrac{8\sqrt{21\pi}}{21}\,Y_{31},\qquad
Y^{\rm B}_{33}=\sin^3\theta\,e^{3i\varphi}=-\tfrac{8\sqrt{35\pi}}{35}\,Y_{33},
\end{equation*}
and those with $\ell=2,4,6$ are given in its Eq.~(A1). Its linear tide is $A^{(1)}=\mathcal E'M^3T_3Y^{\rm B}_{31}$. Since $A=2(\phi-\bar\phi)$ at linear order, this is the tide~\eqref{eq:tideoct} with $\varepsilon=-\frac{4\sqrt{21\pi}}{21}\,\mathcal E'M^3$. Its decaying solution is $\frac8{15}D_3$, normalized so that its logarithm is $\frac12T_3\log\frac{x+1}{x-1}$. With these conversions, Eq.~\eqref{eq:u2} reproduces its Eq.~(A2), and Eq.~\eqref{eq:uboct} the decaying term of its Eq.~(18). Its Eq.~(17) gives the coefficient $c=448/1287$ of $T_3\log(x+1)$ in $a_{33}$, the cubic $Y^{\rm B}_{33}$ component of $A$ in units of $(\mathcal E'M^3)^3$. The logarithm of $A^{(3)}$ comes only from the term $2\phi^{(3)}$, so that
\begin{equation*}
c=2\alpha^{\rm oct}_3\Big(\frac{4\sqrt{21\pi}}{21}\Big)^3\frac{35}{8\sqrt{35\pi}}=\frac{448}{1287}.
\end{equation*}

\appsection{The quartic operators and the matching}{app:operators}

This appendix defines the operator bases in which we quote the couplings and matches them, tide by tide, to the order-by-order solution of App.~\ref{app:gauge}. The general formula of App.~\ref{app:general} reproduces the results.

\emph{Operators.} The quartic couplings of the moments $(\partial E)_{\ell_i}$, $i=1,\dots,4$, are the rotational invariants of their product, and parity requires $|\vec\ell|=\sum_i\ell_i$ to be even. When the four fields form two pairs, the number of invariants is the number of multipoles $J$ common to $(\partial E)_{\ell_1}\otimes(\partial E)_{\ell_2}$ and $(\partial E)_{\ell_3}\otimes(\partial E)_{\ell_4}$, each product symmetrized when its two fields coincide; the symmetric square of $\ell$ contains the even $J\le2\ell$. For $(2,2,2,\ell_4)$ it is the multiplicity of $\ell_4$ in the symmetric cube of $\ell=2$, which contains $J=0,2,3,4,6$ once each, and the symmetric fourth powers of $\ell=2$ and $\ell=3$ contain one and two invariants. Through $|\vec\ell|=12$, and for the family $(2,2,\ell,\ell+2)$, we use the bases
\begin{center}\small
\begin{tabular}{c|c|c|c|l}
$\vec\ell$ & $|\vec\ell|$ & PN & \# & operators\\\hline
$(2,2,2,2)$ & 8 & 11 & 1 & $(E_{ab}E_{ab})^2$\\
$(2,2,2,4)$ & 10 & 13 & 1 & $E_{ai}E_{bi}E_{cd}E_{abcd}$\\
$(2,2,3,3)$ & 10 & 13 & 3 & $E_{ab}E_{ab}E_{ijk}E_{ijk}$, $E_{ab}E_{bc}E_{aij}E_{cij}$, $E_{ab}E_{cd}E_{abi}E_{cdi}$\\
$(2,2,2,6)$ & 12 & 15 & 1 & $E_{ab}E_{cd}E_{ef}E_{abcdef}$\\
$(2,2,4,4)$ & 12 & 15 & 3 & $E_{ab}E_{ab}E_{ijkl}E_{ijkl}$, $E_{ab}E_{bc}E_{aijk}E_{cijk}$, $E_{ab}E_{cd}E_{abij}E_{cdij}$\\
$(2,3,3,4)$ & 12 & 15 & 3 & $E_{ab}E_{abij}E_{ikl}E_{jkl}$, $E_{ab}E_{bijk}E_{ail}E_{jkl}$, $E_{ab}E_{abi}E_{ijkl}E_{jkl}$\\
$(3,3,3,3)$ & 12 & 15 & 2 & $(E_{ijk}E_{ijk})^2$, $E_{ijk}E_{ilm}E_{jln}E_{kmn}$\\
$(2,2,\ell,\ell+2)$ & $2\ell+6$ & $2\ell+9$ & 2 & $E_{ac}E_{cb}E_{abA}E_A$, $E_{ab}E_{cd}E_{abcB}E_{dB}$
\end{tabular}
\end{center}
where $O^{(\vec\ell)}_i$ is the $i$-th operator of the row, $A$ and $B$ are blocks of $\ell$ and $\ell-1$ indices, and $(2,2,3,5)$ is the family at $\ell=3$. Then $\mathcal L_{\rm tidal}=M^{|\vec\ell|+1}\sum_i\kappa^{(\vec\ell)}_iO^{(\vec\ell)}_i$.

Other contractions reduce to these. For traceless symmetric $3\times3$ matrices the Cayley--Hamilton theorem gives
\begin{equation*}
{\rm tr}(ABAB)=\tfrac12\,{\rm tr}A^2\,{\rm tr}B^2-2\,{\rm tr}(A^2B^2)+({\rm tr}AB)^2.
\end{equation*}
With $A=E_{ab}$ and $B=E_{abI}$, summed over $I$, this gives
\begin{align*}
E_{ab}E_{cd}E_{aci}E_{bdi}&=\tfrac12O^{(2233)}_1-2O^{(2233)}_2+O^{(2233)}_3,\\
E_{ab}E_{cd}E_{acij}E_{bdij}&=\tfrac12O^{(2244)}_1-2O^{(2244)}_2+O^{(2244)}_3,\\
E_{ab}E_{aij}E_{bkl}E_{ijkl}&=\tfrac12O^{(2334)}_1-2O^{(2334)}_2+O^{(2334)}_3.
\end{align*}
Also
\begin{equation*}
{\rm tr}E^4=\tfrac12\,({\rm tr}E^2)^2,\quad
E_{ijk}E_{ijl}E_{kmn}E_{lmn}=\tfrac12\,(E_{ijk}E_{ijk})^2-E_{ijk}E_{ilm}E_{jln}E_{kmn}.
\end{equation*}
We checked these identities, and the independence of each basis, on generic tides. 

\emph{Comparison with Ref.~\cite{Bucciotti:2026ydb}.} \ Reference~\cite{Bucciotti:2026ydb} uses $-(\partial E)_\ell$ for our $(\partial E)_\ell$, which leaves quartic couplings unchanged, and writes the octupolar couplings as
\begin{equation*}
\frac{M^{13}}{24}\int d\tau\,\big[k_a\,(E_{ijk}E_{ijk})^2+k_b\,E_{ijk}E_{ilm}E_{jln}E_{kmn}\big],
\end{equation*}
with
\begin{equation*}
    k_a=-\frac{16}{2413125},\qquad k_b=\frac{32}{289575}.
\end{equation*}
Its operators are $O^{(3333)}_{1,2}$ of the table above, so the couplings are related by
\begin{equation*}
    \kappa^{(3333)}_{1,2}=\tfrac1{24}\,k_{a,b},
\end{equation*}
which gives $\kappa^{(3333)}_i=\big(-\frac{2}{7239375},\frac{4}{868725}\big)$, in agreement with Table~\ref{tab:couplings}.

\emph{Comparison with Ref.~\cite{Zhang:2026uuv}.} 
At zero charge, Ref.~\cite{Zhang:2026uuv} writes the quartic Lagrangian of two quadrupoles and two octupoles as $\frac{M^{11}}{4}\sum_i\kappa'_iO'_i$, with
\begin{equation*}
O'_1=E_{ab}E_{ab}E_{ijk}E_{ijk},\qquad O'_2=E_{ab}E_{bc}E_{aij}E_{cij},\qquad O'_3=E_{ab}E_{cd}E_{aci}E_{bdi},
\end{equation*}
and
\begin{equation*}
    \kappa'_i=\frac{64}{1002375}\,(18,\,-35,\,-10).
\end{equation*}
Its tidal moments are $-(\partial E)_\ell$, as in Ref.~\cite{Bucciotti:2026ydb}, which leaves quartic couplings unchanged. In terms of the operators of Eq.~\eqref{eq:O2233},
\begin{equation*}
O'_1=O_1,\qquad O'_2=O_2,\qquad O'_3=\tfrac12O_1-2O_2+O_3,
\end{equation*}
where the last relation is the identity we proved previously. The couplings are therefore related by
\begin{equation*}
\kappa_1=\tfrac14\big(\kappa'_1+\tfrac12\kappa'_3\big),\qquad
\kappa_2=\tfrac14\big(\kappa'_2-2\kappa'_3\big),\qquad
\kappa_3=\tfrac14\,\kappa'_3,
\end{equation*}
which gives $\kappa_i=\frac{16}{1002375}(13,-15,-10)$, in agreement with Eq.~\eqref{eq:k2233}.

\emph{Matching.} In the static weak field the action for $\phi$ is $-\frac1{8\pi}\int dt\,d^3x\,(\partial\phi)^2$, and varying $S^{(3)}_{\rm Love}$ gives $\Delta\phi=4\pi(-1)^{\ell+1}P_{i_1\cdots i_\ell}\,\partial_{i_1}\cdots\partial_{i_\ell}\delta^3(\mathbf x)$, with $P_{i_1\cdots i_\ell}$ the symmetric trace-free part of $\partial\mathcal L_{\rm tidal}/\partial E_{i_1\cdots i_\ell}$ (all components treated as independent). The solution is Eq.~\eqref{eq:resp}, with $n^i=x^i/R$. We use tides
\begin{equation*}
\phi_{\rm tide}=p\,(R/M)^{\ell_p}Y_{\ell_pm_p}+q\,(R/M)^{\ell_q}Y_{\ell_qm_q},
\end{equation*}
or a single harmonic with amplitude $p$, and match the response of order $p^2q$ (or $p^3$) along $Y_{\rm out}=Y_{\ell,2m_p+m_q}$, writing $f|_{Y_{\rm out}}:=\int d\Omega\,Y^*_{\rm out}f$. In the EFT the moments are constant tensors, and in units $M=1$
\begin{equation*}
R^\ell P_{i_1\cdots i_\ell}n^{i_1}\cdots n^{i_\ell}=\frac{d}{dt}\,\mathcal L_{\rm tidal}\big(E_{i_1\cdots i_\ell}+t\,x^{i_1}\cdots x^{i_\ell}\big)\Big|_{t=0}
\end{equation*}
up to trace terms, which do not reach $Y_{\rm out}$; only the moment of rank $\ell$ is shifted. This gives $\phi_{\rm resp}|_{Y_{\rm out}}=c_{\rm EFT}\,p^2q\,(M/R)^{\ell+1}/\pi$, with $c_{\rm EFT}$ linear in the couplings. In GR, Eq.~\eqref{eq:ubgen} gives $\phi^{\rm b}|_{Y_{\rm out}}=k\,p^2q\,x^{-\ell-1}+\dots$, with $x\simeq R/M$ at large $R$, and we set $c_{\rm GR}=\pi k$; the factor $\pi$ removes the $1/\pi$ of any product of three normalized harmonics. Table~\ref{tab:resp} lists both sides.

\begin{table}[h]
\caption{\label{tab:resp}Matching data. In each tide the first harmonic listed carries $p$, and $Y_{\rm out}=Y_{\ell,2m_p+m_q}$. $c_{\rm EFT}$ and $c_{\rm GR}$ are the coefficients of $p^2q\,(M/R)^{\ell+1}/\pi$ ($p^3$ for a single harmonic) in $\phi_{\rm resp}|_{Y_{\rm out}}$ and $\phi^{\rm b}|_{Y_{\rm out}}$, and matching requires $c_{\rm EFT}=c_{\rm GR}$. Last column: the coupling that the row determines, given those above it, or ``check'' if it repeats a determination. Within each block, $\kappa_i$ stands for $\kappa^{(\vec\ell)}_i$. $0^*$: axisymmetric tide, zero forced by the vanishing of the axisymmetric response~\cite{Gurlebeck:2015xpa,Poisson:2021yau,Combaluzier-Szteinsznaider:2024sgb,Kehagias:2024rtz}.}
\small\renewcommand{\arraystretch}{1.3}
\begin{tabular}{c|c|c|l|c|c}
& tide & $Y_{\rm out}$ & $c_{\rm EFT}$ & $c_{\rm GR}=\pi k$ & gives\\\hline
$(2,2,2,2)$ & $Y_{22}+Y_{2,-2}$ & $Y_{22}$ & $360\,\kappa$ & $0$ & $\kappa$\\
 & $Y_{20}$ & $Y_{20}$ & $180\,\kappa$ & $0^*$ & check\\\hline
$(2,2,2,4)$ & $Y_{21}$ & $Y_{43}$ & $\frac{75}2\sqrt{42}\,\kappa$ & $0$ & $\kappa$\\
 & $Y_{20}$ & $Y_{40}$ & $90\sqrt5\,\kappa$ & $0^*$ & check\\\hline
$(2,2,3,3)$ & $Y_{21}+Y_{31}$ & $Y_{33}$ & $-45\sqrt{15}\,\kappa_2$ & $\frac{16}{1485}\sqrt{15}$ & $\kappa_2$\\
 & $Y_{21}+Y_{3,-3}$ & $Y_{3,-1}$ & $-45\sqrt{15}\,\kappa_2$ & $\frac{16}{1485}\sqrt{15}$ & check\\
 & $Y_{22}+Y_{3,-1}$ & $Y_{33}$ & $90\sqrt{15}\,\kappa_3$ & $-\frac{64}{4455}\sqrt{15}$ & $\kappa_3$\\
 & $Y_{22}+Y_{3,-2}$ & $Y_{32}$ & $450\,\kappa_3$ & $-\frac{64}{891}$ & check\\
 & $Y_{22}+Y_{3,-3}$ & $Y_{31}$ & $90\sqrt{15}\,\kappa_3$ & $-\frac{64}{4455}\sqrt{15}$ & check\\
 & $Y_{30}+Y_{21}$ & $Y_{21}$ & $378\,(5\kappa_1+2\kappa_2+\kappa_3)$ & $\frac{224}{1485}$ & $\kappa_1$\\
 & $Y_{20}+Y_{30}$ & $Y_{30}$ & $90\,(15\kappa_1+7\kappa_2+9\kappa_3)$ & $0^*$ & check\\\hline
$(2,2,2,6)$ & $Y_{21}$ & $Y_{63}$ & $\frac{16200}{13}\sqrt{182}\,\kappa$ & $0$ & $\kappa$\\
 & $Y_{20}$ & $Y_{60}$ & $\frac{24300}{13}\sqrt{65}\,\kappa$ & $0^*$ & check\\\hline
$(2,2,3,5)$ & $Y_{22}+Y_{30}$ & $Y_{54}$ & $-\frac{5670}{11}\sqrt{110}\,\kappa_2$ & $-\frac{1792}{7007715}\sqrt{110}$ & $\kappa_2$\\
 & $Y_{21}+Y_{31}$ & $Y_{53}$ & $\frac{945}{11}\sqrt{165}\,(5\kappa_1+4\kappa_2)$ & $0$ & $\kappa_1$\\
 & $Y_{20}+Y_{30}$ & $Y_{50}$ & $\frac{1350}{11}\sqrt{77}\,(5\kappa_1+4\kappa_2)$ & $0^*$ & check\\\hline
$(2,2,4,4)$ & $Y_{21}+Y_{42}$ & $Y_{44}$ & $-1350\sqrt7\,\kappa_2$ & $\frac{128}{19305}\sqrt7$ & $\kappa_2$\\
 & $Y_{21}+Y_{4,-4}$ & $Y_{4,-2}$ & $-1350\sqrt7\,\kappa_2$ & $\frac{128}{19305}\sqrt7$ & check\\
 & $Y_{22}+Y_{4,-1}$ & $Y_{43}$ & $2700\sqrt7\,\kappa_3$ & $-\frac{256}{127413}\sqrt7$ & $\kappa_3$\\
 & $Y_{20}+Y_{41}$ & $Y_{41}$ & $225\,(168\kappa_1+73\kappa_2+72\kappa_3)$ & $\frac{1216}{212355}$ & $\kappa_1$\\
 & $Y_{20}+Y_{40}$ & $Y_{40}$ & $180\,(210\kappa_1+95\kappa_2+108\kappa_3)$ & $0^*$ & check\\\hline
$(2,3,3,4)$ & $Y_{32}+Y_{20}$ & $Y_{44}$ & $-525\sqrt{14}\,\kappa_2$ & $\frac{256}{127413}\sqrt{14}$ & $\kappa_2$\\
 & $Y_{31}+Y_{21}$ & $Y_{43}$ & $\frac{105}2\sqrt{42}\,(12\kappa_1+7\kappa_2)$ & $-\frac{512}{212355}\sqrt{42}$ & $\kappa_1$\\
 & $Y_{31}+Y_{22}$ & $Y_{44}$ & $210\sqrt{21}\,(6\kappa_1+\kappa_2)$ & $-\frac{1792}{637065}\sqrt{21}$ & check\\
 & $Y_{33}+Y_{2,-2}$ & $Y_{44}$ & $3150\sqrt{21}\,\kappa_3$ & $\frac{1024}{212355}\sqrt{21}$ & $\kappa_3$\\
 & $Y_{30}+Y_{20}$ & $Y_{40}$ & $126\sqrt5\,(12\kappa_1+7\kappa_2+30\kappa_3)$ & $0^*$ & check\\\hline
$(3,3,3,3)$ & $Y_{31}$ & $Y_{33}$ & $1512\sqrt{15}\,\kappa_2$ & $\frac{224}{32175}\sqrt{15}$ & $\kappa_2$\\
 & $Y_{32}+Y_{3,-1}$ & $Y_{33}$ & $3780\sqrt{15}\,\kappa_2$ & $\frac{112}{6435}\sqrt{15}$ & check\\
 & $Y_{30}+Y_{32}$ & $Y_{32}$ & $5670\,(10\kappa_1-\kappa_2)$ & $-\frac{448}{10725}$ & $\kappa_1$\\
 & $Y_{30}$ & $Y_{30}$ & $1134\,(50\kappa_1+3\kappa_2)$ & $0^*$ & check
\end{tabular}
\end{table}

All checks in Table~\ref{tab:resp} are satisfied exactly, and for the single-operator blocks the axisymmetric check alone gives $\kappa=0$. The rows $Y_{22}+Y_{2,-2}$, $Y_{30}+Y_{21}$, $Y_{20}+Y_{41}$ and $Y_{30}+Y_{32}$ and all axisymmetric rows use the quadratic $\ell=0$ sector, and $Y_{22}+Y_{3,m'}$, $Y_{30}+Y_{21}$, $Y_{33}+Y_{2,-2}$ and the axisymmetric rows with both $\ell=2$ and $\ell=3$ the $\ell=1$ sector (App.~\ref{app:gauge}). The resulting couplings are those of Table~\ref{tab:couplings}.

\emph{Size of the couplings.} With $\mathcal G=\int d\Omega\,Y^*_{\rm out}Y_{\ell_pm_p}^2Y_{\ell_qm_q}$, the applied product is $\phi_p^2\phi_q|_{Y_{\rm out}}=\mathcal G\,p^2q\,(R/M)^{2\ell_p+\ell_q}$ and the response is $k\,p^2q\,(M/R)^{\ell+1}$. Their ratio is $\hat k\,(M/R)^{|\vec\ell|+1}$, with $\hat k=k/\mathcal G$ independent of $p$, $q$ and of all normalizations. Its modulus is one at the radius $R_{\rm nat}$ of Eq.~\eqref{eq:khat}. 

\emph{The $(2,2,\ell,\ell+2)$ family.} For $\ell=3,\dots,9$ the tides $Y_{22}+Y_{\ell0}$ and $Y_{21}+Y_{\ell1}$ fix $\kappa_2$ and $\kappa_1$, and the response to $Y_{20}+Y_{\ell0}$ then vanishes. We find $\kappa_1=-\frac{\ell+1}{2\ell-1}\kappa_2$ and
\begin{center}\small
\begin{tabular}{c|l|c|c}
$\ell$ & $\kappa_2$ & $\hat k$ & $R_{\rm nat}/M$\\\hline
3 & $128/258011325$ & $1.2\cdot10^{-2}$ & 0.71\\
4 & $2048/430448893875$ & $4.5\cdot10^{-3}$ & 0.70\\
5 & $38144/1553777023924125$ & $1.4\cdot10^{-3}$ & 0.68\\
6 & $1553408/18477940125875855625$ & $3.9\cdot10^{-4}$ & 0.66\\
7 & $177664/852624951522557338125$ & $1.1\cdot10^{-4}$ & 0.65\\
8 & $868352/2206921307214040913120625$ & $3.0\cdot10^{-5}$ & 0.64\\
9 & $446464/761387850988844115026615625$ & $8.1\cdot10^{-6}$ & 0.63
\end{tabular}
\end{center}
with $\hat k$ and $R_{\rm nat}$ for the tide $Y_{22}+Y_{\ell0}$. Equations~\eqref{eq:familykhat} and~\eqref{eq:familykappa} reproduce these values.

\emph{Channels and signs.} For $(2,2,3,3)$ the squares $C_J=(E_{ab}\otimes E_{ijk})_J\cdot(E_{ab}\otimes E_{ijk})_J$, $J=1,\dots,5$, in the notation of Eq.~\eqref{eq:Lchannel}, span the invariants, with two linear relations. The parity-odd channels $J=2,4$, which are the axial ones of App.~\ref{app:general}, are the cross products $\mathcal M_{ab}=\epsilon_{ij\langle a}E_{b\rangle jk}E_{ik}$ and $\mathcal M_{abcd}$, so that $C_2\propto \mathcal M_{ab}\mathcal M_{ab}$ and $C_4\propto \mathcal M_{abcd}\mathcal M_{abcd}$. They vanish for coaxial axisymmetric tides, since $\langle2\,0\,3\,0|J\,0\rangle=0$ for even $J$, while $C_1$ does not, so the invariants with no axisymmetric response are exactly those spanned by $C_2$ and $C_4$. The matching selects $C_4$ alone, Eq.~\eqref{eq:square}, which we verified on generic tides. No such zero occurs in the other three-operator blocks. For $(2,2,4,4)$ the invariants with no axisymmetric response are spanned by the squares $C_3$ and $C_5$ of the parity-odd channels of $E_{ab}\otimes E_{ijkl}$, and $F:=\sum_i\kappa_iO_i=A_3C_3+A_5C_5$ with $A_3/A_5<0$. For $(2,3,3,4)$ both parity-odd products $(E_{ab}\otimes E_{ijk})_J\cdot(E_{lmn}\otimes E_{pqrs})_J$, $J=2,4$, appear.

Apart from $(2,2,3,3)$, no tidal Lagrangian through 15PN has a definite sign. Those of $(2,3,3,4)$ and $(2,2,\ell,\ell+2)$ are linear in one of the fields. For $(2,2,4,4)$, $F/(E_{ab}E_{ab}\,E_{ijkl}E_{ijkl})$ ranges over $[-9.4\cdot10^{-8},\,1.6\cdot10^{-6}]$ for random real tides. For $(3,3,3,3)$, $F=\kappa^{(3333)}_2[\Theta-\frac3{50}(E_{ijk}E_{ijk})^2]$ with $\Theta=E_{ijk}E_{ilm}E_{jln}E_{kmn}$. The ratio $\Theta/(E_{ijk}E_{ijk})^2$ is $3/50$ for an axisymmetric octupole, $0$ for $\phi_{\rm tide}\propto R^3\,{\rm Re}\,Y_{33}$ and $1/6$ for $\phi_{\rm tide}\propto R^3\,{\rm Im}\,Y_{32}$, so that $F/(E_{ijk}E_{ijk})^2=0$, $-2/7239375$ and $+32/65154375$. The last two are the minimum and the maximum over all octupoles, found numerically. When $E_{ab}=0$ the $(3,3,3,3)$ term is the leading one, and its sign depends on the tide.

\appsection{The general formula}{app:general}

This appendix evaluates Eq.~\eqref{eq:I} for general multipoles. The linear tide is $\phi^{(1)}=\sum_{i=1}^3\varepsilon_i\,T_{\ell_i}Y_i$, with $Y_i=Y_{\ell_im_i}$, $\ell_i\ge2$ and independent amplitudes $\varepsilon_i$, and the response is along $Y_{\ell_4m_4}$, with $m_4=m_1+m_2+m_3$. We write $Y_4=Y_{\ell_4,-m_4}=(-1)^{m_4}Y^*_{\ell_4m_4}$, $L_i=\ell_i(\ell_i+1)$ and $L_J=J(J+1)$, and $I_{\ell_4}$ is the coefficient of $\varepsilon_1\varepsilon_2\varepsilon_3$ in Eq.~\eqref{eq:I}. It vanishes unless $|\vec\ell|$ is even. When two or three of the tides coincide, as in Eq.~\eqref{eq:tide}, the coefficient of $p^2q$ or $p^3$ in Eq.~\eqref{eq:I} is $I_{\ell_4}/2!$ or $I_{\ell_4}/3!$. The integrals over $x$ below run from $-1$ to $1$, and their integrands are polynomials.

\emph{Angular factors.} For a pair $(i,j)$ of the four harmonics and a multipole $J$, let
\begin{equation}\label{eq:V}
V_{ij}=Y_iY_j\quad(\ell_i+\ell_j+J\ \text{even}),\qquad
V_{ij}=\epsilon^{AB}D_AY_i\,D_BY_j\quad(\ell_i+\ell_j+J\ \text{odd}),
\end{equation}
the polar and axial products of the two harmonics. The angular factors of Eq.~\eqref{eq:general} are
\begin{equation}\label{eq:Pi}
\Pi_J(ij|kl):=\sum_{m=-J}^{J}\int Y^*_{Jm}V_{ij}\,d\Omega\int Y_{Jm}V_{kl}\,d\Omega ,
\qquad \max(|\ell_i-\ell_j|,|\ell_k-\ell_l|)\le J\le\min(\ell_i+\ell_j,\ell_k+\ell_l).
\end{equation}
In terms of $3j$ symbols,
\begin{equation}\label{eq:reduced}
\int Y^*_{Jm}V_{ij}\,d\Omega=(-1)^m\langle\ell_i\ell_j\|J\rangle\begin{pmatrix}\ell_i&\ell_j&J\\m_i&m_j&-m\end{pmatrix},
\end{equation}
\begin{equation}\label{eq:reducedME}
\langle\ell_i\ell_j\|J\rangle=\sqrt{\frac{(2\ell_i+1)(2\ell_j+1)(2J+1)}{4\pi}}\times
\begin{cases}\begin{pmatrix}\ell_i&\ell_j&J\\0&0&0\end{pmatrix}&\text{(polar)},\\[8pt]
-i\sqrt{L_iL_j}\begin{pmatrix}\ell_i&\ell_j&J\\-1&1&0\end{pmatrix}&\text{(axial)},\end{cases}
\end{equation}
so that, with $m_i$ the label of $Y_i$ ($-m_4$ for $Y_4$) and $m_i+m_j+m_k+m_l=0$,
\begin{equation}\label{eq:Pi3j}
\Pi_J(ij|kl)=(-1)^{m_i+m_j}\,\langle\ell_i\ell_j\|J\rangle\,\langle\ell_k\ell_l\|J\rangle
\begin{pmatrix}\ell_i&\ell_j&J\\m_i&m_j&m_k+m_l\end{pmatrix}\begin{pmatrix}\ell_k&\ell_l&J\\m_k&m_l&m_i+m_j\end{pmatrix}.
\end{equation}
The sign convention of $\epsilon^{AB}$ cancels in $\Pi_J$. The angular factor of the contact term is the integral of the four harmonics, which equals the sum of the polar factors of one pairing,
\begin{equation}\label{eq:four}
\Pi_{\rm c}:=\int Y_1Y_2Y_3Y_4\,d\Omega=\sum_{J\ \text{polar}}\Pi_J(12|34).
\end{equation}
The factors of the three pairings are related by Eq.~\eqref{eq:crossing} and by the same equation for $(23|14)$, where $J$ runs over the polar and axial channels of $(12|34)$. The crossing kernels are
\begin{equation}\label{eq:X}
\begin{split}
X_{J'J}(13|24)&=(-1)^{\ell_2+\ell_3}\,(2J+1)
\begin{Bmatrix}\ell_1&\ell_2&J\\ \ell_4&\ell_3&J'\end{Bmatrix}
\frac{\langle\ell_1\ell_3\|J'\rangle\langle\ell_2\ell_4\|J'\rangle}{\langle\ell_1\ell_2\|J\rangle\langle\ell_3\ell_4\|J\rangle},\\
X_{J'J}(23|14)&=(-1)^{\ell_2+\ell_3+J}\,(2J+1)
\begin{Bmatrix}\ell_2&\ell_1&J\\ \ell_4&\ell_3&J'\end{Bmatrix}
\frac{\langle\ell_2\ell_3\|J'\rangle\langle\ell_1\ell_4\|J'\rangle}{\langle\ell_1\ell_2\|J\rangle\langle\ell_3\ell_4\|J\rangle},
\end{split}
\end{equation}
with $6j$ symbols in braces.

\emph{The quadratic field of a pair.} The part of the quadratic solution proportional to $\varepsilon_1\varepsilon_2$ has the multipoles $|\ell_1-\ell_2|\le J\le\ell_1+\ell_2$, and its component along $Y_{Jm}$ is $\varepsilon_1\varepsilon_2\int Y^*_{Jm}V_{12}\,d\Omega$ times a function of $x$, which we label by $J$ and the pair, as in $\phi_J(12)$. For polar $J\ge2$ the axial function vanishes, Eq.~\eqref{eq:HK} gives
\begin{equation}\label{eq:H2J}
H_{2,J}(12)=\frac{4\,[(L_1-L_2)^2-L_J(L_1+L_2)]}{L_J(L_J-2)}\,T_{\ell_1}T_{\ell_2},
\end{equation}
and $\phi_J(12)$ obeys $\mathcal L_J\phi_J(12)=S_J(12)$, with the source of Eq.~\eqref{eq:Sl},
\begin{equation}\label{eq:SJ}
\begin{split}
S_J(12)={}&\frac{H_{2,J}(12)'}2-\frac{x\,H_{2,J}(12)}{x^2-1}
+\Big(\frac{8L_1}{L_2-2}+\frac{8L_2}{L_1-2}\Big)\frac{x\,T_{\ell_1}T_{\ell_2}}{x^2-1}\\
&+\Big(6-\frac{2(L_1-L_2)}{L_J}+\frac{4L_2}{L_1-2}\Big)T_{\ell_1}'T_{\ell_2}
+\Big(6+\frac{2(L_1-L_2)}{L_J}+\frac{4L_1}{L_2-2}\Big)T_{\ell_1}T_{\ell_2}' .
\end{split}
\end{equation}
The functions $T_n$, $n\ge2$, are orthogonal on $[-1,1]$ and satisfy $\mathcal L_JT_n=[n(n+1)-L_J]\,T_n$, so
\begin{equation}\label{eq:modes}
\phi_J(12)=\sum_n\frac{s_n(12)}{N_n\,[n(n+1)-L_J]}\,T_n,\qquad s_n(12)=\int T_n\,S_J(12)\,dx,\qquad
N_n=\int T_n^2\,dx=\frac{2^{2n+1}(n!)^2\,(n-2)!\,(n+2)!}{(2n+1)\,[(2n)!]^2}.
\end{equation}
$S_J(12)$ has parity $(-1)^{J+1}$, so only the $n$ with $n+J$ odd contribute, and $s_n(12)=0$ unless $|\ell_1-\ell_2|<n<\ell_1+\ell_2$. The mode $n=J$ is absent, and Eq.~\eqref{eq:modes} is the covariant solution of App.~\ref{app:decaying}. For axial $J\ge2$, $\phi$, $H_2$ and $K$ vanish and Eq.~\eqref{eq:axial} gives $h_{1,J}(12)=4(x^2-1)(T_{\ell_1}T_{\ell_2}'-T_{\ell_1}'T_{\ell_2})/[L_J(L_J-2)]$.

\emph{Exchange terms.} The terms of the cubic source $S_{\ell_4}$, Eq.~\eqref{eq:Sl}, that contain the quadratic field of the pair $(1,2)$ multiply it by the linear fields of tide 3. Projected on $Y_{\ell_4m_4}$, their angular integrals reduce to $\int Y_{Jm}V_{34}\,d\Omega$ times polynomials in $L_3$, $L_4$ and $L_J$, by identities such as $2D_Af\,D^Ag=D^2(fg)-f\,D^2g-g\,D^2f$, and the sum over $m$ gives $\Pi_J(12|34)$. The pairs $(1,3)$ and $(2,3)$ give the other two pairings of Eq.~\eqref{eq:general}, with the indices relabeled. The index 4 is in the second pair in each case.

In a polar channel $T_{\ell_4}S_{\ell_4}$ is linear in $\phi_J(12)$ and $\phi_J(12)'$, with further terms fixed by $H_{2,J}(12)$, by $K$ and by the linear fields. After an integration by parts the coefficient of $\phi_J(12)$ is $S_J(34)$, Eq.~\eqref{eq:SJ} with the indices 3 and 4, plus $\mathcal L_J$ acting on a combination of $x\,T_{\ell_3}T_{\ell_4}/(x^2-1)$, $T_{\ell_3}'T_{\ell_4}$ and $T_{\ell_3}T_{\ell_4}'$. With Eq.~\eqref{eq:modes}, $S_J(34)$ gives a sum over the modes $T_n$. In the other part $\mathcal L_J$ is moved to $\phi_J(12)$ and gives $S_J(12)$. A symbolic computation for general $L_i$ and $L_J$ gives
\begin{equation}\label{eq:IJ}
\begin{split}
I_J(12|34)={}&\sum_n\frac{s_n(12)\,s_n(34)}{N_n\,[n(n+1)-L_J]}\\
&+\int\bigg\{S_J(12)\Big[\Big(\frac{L_3-L_4}{L_J}-\frac{L_3-L_4-2}{L_J-2}-\frac{4}{L_3-2}\Big)T_{\ell_3}'T_{\ell_4}
-\Big(\frac{4(L_3+L_4-L_J)}{L_4(L_4-2)}+\frac{8}{L_3-2}\Big)\frac{x\,T_{\ell_3}T_{\ell_4}}{x^2-1}\\
&\hspace{6.5em}+\Big(\frac{L_3-L_4+2}{L_J-2}-\frac{L_3-L_4}{L_J}-\frac{2(L_3+L_4-L_J)}{L_4(L_4-2)}\Big)T_{\ell_3}T_{\ell_4}'\Big]\\
&\;+H_{2,J}(12)\Big[\frac{2}{L_J-2}\Big(\frac{4\,T_{\ell_3}T_{\ell_4}}{(x^2-1)^2}+T_{\ell_3}'T_{\ell_4}'\Big)
-\frac{(L_J-L_3)^2-L_4(L_J+L_3)}{(L_3-2)(L_4-2)L_4}\,\frac{[(x^2-1)T_{\ell_3}]'\,[(x^2-1)T_{\ell_4}]'}{(x^2-1)^2}\\
&\hspace{6.5em}-\frac{L_3+3L_4-L_J}{L_4}\,\frac{T_{\ell_3}T_{\ell_4}}{x^2-1}+\frac{L_3+L_4-L_J}{4}\,T_{\ell_3}T_{\ell_4}-(x^2-1)\,T_{\ell_3}'T_{\ell_4}'\Big]\\
&\;+\frac{2}{L_J(L_J-2)}\Big[\frac{16L_J(L_1+L_2-4)}{(L_1-2)(L_2-2)}\,\frac{x\,T_{\ell_1}T_{\ell_2}}{(x^2-1)^2}
+\Big(L_1-L_2-L_J+\frac{8L_J}{(L_1-2)(x^2-1)}\Big)T_{\ell_1}'T_{\ell_2}\\
&\hspace{6.5em}+\Big(L_2-L_1-L_J+\frac{8L_J}{(L_2-2)(x^2-1)}\Big)T_{\ell_1}T_{\ell_2}'\Big]\\
&\hspace{4em}\times\Big[\frac{16x\,T_{\ell_3}T_{\ell_4}}{x^2-1}-\big(8+L_4(x^2-1)\big)T_{\ell_3}'T_{\ell_4}-\big(8+L_3(x^2-1)\big)T_{\ell_3}T_{\ell_4}'+4x(x^2-1)\,T_{\ell_3}'T_{\ell_4}'\Big]\\
&\;+\frac{1}{L_J-2}\Big[2(L_1+L_2-L_J)T_{\ell_1}T_{\ell_2}+\frac{16L_J\,[(x^2-1)T_{\ell_1}]'\,[(x^2-1)T_{\ell_2}]'}{(L_1-2)(L_2-2)\,(x^2-1)^2}\Big]
\Big[\frac{4T_{\ell_3}T_{\ell_4}}{x^2-1}+(x^2-1)T_{\ell_3}'T_{\ell_4}'\Big]\bigg\}dx ,
\end{split}
\end{equation}
where $n$ runs over $\max(|\ell_1-\ell_2|,|\ell_3-\ell_4|)<n<\min(\ell_1+\ell_2,\ell_3+\ell_4)$ with $n+J$ odd. The sum is the exchange of $\phi_J(12)$ between the two pairs. The integral collects the term in which $\mathcal L_J$ acts on $\phi_J(12)$ and the contributions of $H_{2,J}(12)$ and of $K$. In an axial channel the quadratic field is algebraic and, after an integration by parts,
\begin{equation}\label{eq:IJaxial}
I_J(12|34)=\frac{4}{L_J(L_J-2)}\int T_{\ell_4}\Big\{(L_2-L_1)\,T_{\ell_1}T_{\ell_2}T_{\ell_3}
+2\,\big(T_{\ell_1}T_{\ell_2}'-T_{\ell_1}'T_{\ell_2}\big)\Big[(x^2-1)\,T_{\ell_3}'+\frac{2(L_J-2)}{(L_3-2)L_4}\,\frac{[(x^2-1)T_{\ell_3}]'}{x^2-1}\Big]\Big\}\,dx .
\end{equation}

\emph{The channels $J=0,1$.} These channels occur for $|\ell_1-\ell_2|\le1$ and $|\ell_3-\ell_4|\le1$, in polar form only, and their quadratic fields are those of App.~\ref{app:gauge}. Single coefficients of Eqs.~\eqref{eq:SJ} and~\eqref{eq:IJ} have poles at $L_J=0$ and $L_J=2$. As a function of $L_J$, with the range of $n$ fixed, $I_J(12|34)$ is regular there, and its value at $L_J=0$ or $2$ equals the amplitude computed from the quadratic $\ell=0,1$ fields solved directly. We checked this for 49 multiplets at $J=0$ and 169 at $J=1$.

\emph{Contact term.} The products of the linear fields of the three tides give $\Pi_{\rm c}\,I_{\rm c}$, with
\begin{equation}\label{eq:Ic}
\begin{split}
I_{\rm c}=\frac{16}{(L_1-2)(L_2-2)(L_3-2)}\int T_{\ell_4}\bigg\{&8\sum_kL_k(L_k-2)\frac{x^2T_{\ell_1}T_{\ell_2}T_{\ell_3}}{(x^2-1)^2}
+\sum_k\Big[(L_k-2)(L_1+L_2+L_3+L_k-4)T_{\ell_k}T_{\ell_i}'T_{\ell_j}'\\
&+\frac{2x}{x^2-1}\big(2L_i(L_i-3)+2L_j(L_j-3)+L_k(L_i+L_j-4)+8\big)\,T_{\ell_k}'T_{\ell_i}T_{\ell_j}\Big]\bigg\}\,dx ,
\end{split}
\end{equation}
where $k$ runs over the three tides and $i,j$ are the other two. Adding the contact term and the three pairings gives Eq.~\eqref{eq:general}. Integrations by parts move terms between $I_{\rm c}$ and the integrals of Eq.~\eqref{eq:IJ}, and between the pairings, so only the sum is defined.

\emph{Dependence on $L_J$.} At fixed multipoles $I_J(12|34)$ is a rational function of $L_J$. Its polynomial terms are local on the sphere, since $\sum_JL_J\,\Pi_J(12|34)=-\int D^2(Y_1Y_2)\,Y_3Y_4\,d\Omega$ over the polar channels. Its poles at $L_J=n(n+1)$ come from the sum over $n$, and its poles at $L_J=0$ and $2$ from $H_2$ and $h_1$, which carry the factor $1/[L_J(L_J-2)]$. For $\ell_1\neq\ell_2$ and $\ell_3\neq\ell_4$ the poles at $L_J=0$ and $2$ combine into local terms. Let $w_{12}=T_{\ell_1}'T_{\ell_2}-T_{\ell_1}T_{\ell_2}'$. The Legendre equations of $T_{\ell_1}$ and $T_{\ell_2}$ give
\begin{equation}\label{eq:wid}
\mathcal L_J\,w_{12}=(L_1-L_2)\Big[(T_{\ell_1}T_{\ell_2})'-\frac{2x\,T_{\ell_1}T_{\ell_2}}{x^2-1}\Big]-(L_J-2)\,w_{12},
\end{equation}
so that the source~\eqref{eq:SJ} is
\begin{equation}\label{eq:Stilde}
\begin{split}
S_J(12)&=\tilde S(12)+\mathcal L_J\Big[\frac{2\,[(L_1-L_2)^2-L_J(L_1+L_2)]}{(L_1-L_2)\,L_J(L_J-2)}\,w_{12}\Big],\\
\tilde S(12)&=\Big(\frac{8L_1}{L_2-2}+\frac{8L_2}{L_1-2}\Big)\frac{x\,T_{\ell_1}T_{\ell_2}}{x^2-1}
+\Big(6+\frac{4L_2}{L_1-2}-\frac{2(L_1+L_2)}{L_1-L_2}\Big)T_{\ell_1}'T_{\ell_2}
+\Big(6+\frac{4L_1}{L_2-2}+\frac{2(L_1+L_2)}{L_1-L_2}\Big)T_{\ell_1}T_{\ell_2}' .
\end{split}
\end{equation}
$\tilde S(12)$ does not depend on $L_J$. In the sum over $n$ of Eq.~\eqref{eq:IJ}, the second term of $S_J(12)$ contributes $[n(n+1)-L_J]\int T_n[\cdots]dx$, which cancels the denominator and leaves local terms. The vertices can therefore be replaced by $\tilde s_n(12)=\int T_n\tilde S(12)\,dx$, and
\begin{equation}\label{eq:IJLJ}
\begin{split}
I_J(12|34)\big|_{\rm polar}&=\sum_n\frac{\tilde s_n(12)\,\tilde s_n(34)}{N_n\,[n(n+1)-L_J]}+\alpha\,L_J+\beta
+v\,\frac{(L_1-L_2-L_J)(L_3-L_4-L_J)}{4L_J}\\
&\quad+t\,\frac{[(L_1-L_2)^2-L_J(L_1+L_2)]\,[(L_3-L_4)^2-L_J(L_3+L_4)]}{8L_J(L_J-2)},\\
I_J(12|34)\big|_{\rm axial}&=\frac{v}{L_J}+t\,\frac{(L_1-L_2)(L_3-L_4)}{2L_J(L_J-2)},
\end{split}
\end{equation}
where $\alpha$, $\beta$, $v$ and $t$ do not depend on $L_J$, and
\begin{equation}\label{eq:vt}
v=-\frac{16}{(L_3-2)L_4}\int w_{12}\,T_{\ell_4}\,\frac{[(x^2-1)T_{\ell_3}]'}{x^2-1}\,dx,\qquad
t=-\frac{8}{(L_1-L_2)(L_3-L_4)}\int(x^2-1)\,w_{12}\,w_{34}\,dx .
\end{equation}
The coefficients $\alpha$ and $\beta$ come from the expansion of the integrand of Eq.~\eqref{eq:IJ} at large $L_J$. With $S_\infty(12)=\tilde S(12)+2(L_1+L_2)\,w_{12}/(L_1-L_2)$, the limit of $S_J(12)$ at large $L_J$,
\begin{equation}\label{eq:alpha}
\alpha=-\frac v4+\frac{2}{L_4(L_4-2)}\int\frac{[(x^2-1)T_{\ell_4}]'}{x^2-1}\Big[T_{\ell_3}\,S_\infty(12)+\frac{2(L_1+L_2)}{L_3-2}\,\frac{T_{\ell_1}T_{\ell_2}\,[(x^2-1)T_{\ell_3}]'}{x^2-1}\Big]dx ,
\end{equation}
\begin{equation}\label{eq:beta}
\begin{split}
\beta={}&\frac{L_1-L_2+L_3-L_4}{4}\,v-\frac{(L_1+L_2)(L_3+L_4)}{8}\,t\\
&+\int\bigg\{-S_\infty(12)\Big[\frac{2(L_3+L_4)}{L_4(L_4-2)}\,\frac{T_{\ell_3}\,[(x^2-1)T_{\ell_4}]'}{x^2-1}+\frac{4}{L_3-2}\,\frac{T_{\ell_4}\,[(x^2-1)T_{\ell_3}]'}{x^2-1}\Big]\\
&\hspace{3em}-\frac{8}{L_4(L_4-2)}\Big[L_1T_{\ell_1}'T_{\ell_2}+L_2T_{\ell_1}T_{\ell_2}'-(L_1+L_2)\frac{x\,T_{\ell_1}T_{\ell_2}}{x^2-1}\Big]\frac{T_{\ell_3}\,[(x^2-1)T_{\ell_4}]'}{x^2-1}\\
&\hspace{3em}-4\,T_{\ell_1}T_{\ell_2}\Big[\frac{(L_1-L_2)^2+(L_1+L_2)(2L_3+L_4-2)}{(L_3-2)(L_4-2)L_4}\,\frac{[(x^2-1)T_{\ell_3}]'\,[(x^2-1)T_{\ell_4}]'}{(x^2-1)^2}\\
&\hspace{9em}+(L_1+L_2)\Big(\frac{1}{L_4(x^2-1)}-\frac14\Big)T_{\ell_3}T_{\ell_4}\Big]\\
&\hspace{3em}+\Big[\frac{16\,[(x^2-1)T_{\ell_1}]'\,[(x^2-1)T_{\ell_2}]'}{(L_1-2)(L_2-2)\,(x^2-1)^2}-2\,T_{\ell_1}T_{\ell_2}\Big]
\Big[\frac{4T_{\ell_3}T_{\ell_4}}{x^2-1}+(x^2-1)T_{\ell_3}'T_{\ell_4}'\Big]\bigg\}dx .
\end{split}
\end{equation}
The axial line follows from Eq.~\eqref{eq:IJaxial} by an integration by parts. We checked the polar line as a function of $L_J$ for 14 multiplets with $\ell_i\le6$. The combinations that multiply $v$ and $t$ are local as well. The completeness of the vector and of the trace-free tensor harmonics on the sphere gives
\begin{align}
&\sum_{J\ \text{polar}}\frac{(L_1-L_2-L_J)(L_3-L_4-L_J)}{4L_J}\,\Pi_J(12|34)+\sum_{J\ \text{axial}}\frac{\Pi_J(12|34)}{L_J}
=\int Y_1Y_3\,D_AY_2\,D^AY_4\,d\Omega,\label{eq:Vid}\\
&\sum_{J\ \text{polar}}\frac{[(L_1-L_2)^2-L_J(L_1+L_2)]\,[(L_3-L_4)^2-L_J(L_3+L_4)]}{8L_J(L_J-2)}\,\Pi_J(12|34)
+\sum_{J\ \text{axial}}\frac{(L_1-L_2)(L_3-L_4)}{2L_J(L_J-2)}\,\Pi_J(12|34)\nonumber\\
&\hspace{14em}=\int D_{\langle A}Y_1D_{B\rangle}Y_2\;D^{\langle A}Y_3D^{B\rangle}Y_4\,d\Omega,\label{eq:Tid}
\end{align}
with angle brackets for the symmetric trace-free part on the sphere. Each pairing is thus a sum over the modes $T_n$, with residues that factorize and do not depend on $J$, plus terms that are local on the sphere, and the axial channels are among the local terms.

In the sum over the three pairings the local terms combine further. For four distinct multipoles the terms with $\alpha$ and $v$ add up to a multiple of $\Pi_{\rm c}$, and Eq.~\eqref{eq:general} becomes
\begin{equation}\label{eq:vertex}
\begin{split}
I_{\ell_4}=(-1)^{m_4}\bigg\{&\sum_{(ij|kl)}\Big[\sum_{J\ \text{polar}}\Pi_J(ij|kl)\sum_n\frac{\tilde s_n(ij)\,\tilde s_n(kl)}{N_n\,[n(n+1)-L_J]}
+t_{(ij|kl)}\int D_{\langle A}Y_iD_{B\rangle}Y_j\;D^{\langle A}Y_kD^{B\rangle}Y_l\,d\Omega\Big]\\
&+c\,\Pi_{\rm c}\bigg\},
\end{split}
\end{equation}
where the first sum is over the pairings $(12|34)$, $(13|24)$ and $(23|14)$. The subscript $(13|24)$ on $\alpha$, $\beta$, $v$ and $t$ denotes Eqs.~\eqref{eq:vt}--\eqref{eq:beta} with the indices 2 and 3 exchanged, and the subscript $(23|14)$ the same equations with the indices $(1,2,3)$ replaced by $(2,3,1)$. The combinations $\alpha_{(12|34)}-\frac12[v_{(13|24)}+v_{(23|14)}]$, $\alpha_{(13|24)}-\frac12v_{(12|34)}$ and $\alpha_{(23|14)}$ are equal, so the terms with two derivatives add up to $(L_1+L_2+L_3+L_4)\,\alpha_{(23|14)}\,\Pi_{\rm c}$, and
\begin{equation}\label{eq:c}
c=I_{\rm c}+\beta_{(12|34)}+\beta_{(13|24)}+\beta_{(23|14)}+(L_1+L_2+L_3+L_4)\,\alpha_{(23|14)}
+\frac{L_2+L_4}{2}\,v_{(12|34)}+\frac{L_3+L_4}{2}\,\big[v_{(13|24)}+v_{(23|14)}\big].
\end{equation}
The terms other than the sums over $n$ are a quartic vertex that is local on the sphere, with no term of two derivatives. The braces are symmetric in the four harmonics: $c$ and the $t_{(ij|kl)}$ are the same whichever multipole is taken as the response. We checked Eq.~\eqref{eq:vertex} against Eq.~\eqref{eq:general} and this symmetry for four multiplets with $\ell_i\le7$, and the equality of the three combinations by integration by parts at non-integer values of the $L_i$.

When $\ell_1=\ell_2$, $w_{12}$ vanishes and Eq.~\eqref{eq:Stilde} does not apply. For $\ell_1=\ell_2$ and $\ell_3=\ell_4$ the axial amplitude vanishes, Eq.~\eqref{eq:Tid} removes the simple pole at $L_J=2$, and a double pole remains. In the seven multiplets that we tested it is $-12\,L_1L_3\,N_{\ell_1}N_{\ell_3}/(L_J-2)^2$.

\emph{Evaluation of the integrals.} For given multipoles the integrands are polynomials in $x$, and the integrals follow term by term. They can also be done for general multipoles. With $C_k=C^{(5/2)}_k$ the Gegenbauer polynomials and $C_{-1}=0$,
\begin{equation}\label{eq:TC}
T_\ell=\frac{3\cdot2^\ell\,\ell!\,(\ell-2)!}{(2\ell)!}\,(x^2-1)\,C_{\ell-2},\qquad
T_\ell'=\frac{3\cdot2^\ell\,\ell!\,(\ell-2)!}{(2\ell)!}\,\big[\ell\,x\,C_{\ell-2}-(\ell+2)\,C_{\ell-3}\big],
\end{equation}
and the recurrence $(2k+5)\,x\,C_k=(k+1)\,C_{k+1}+(k+4)\,C_{k-1}$ removes the powers of $x$. The integral of three of the $C_k$ is
\begin{equation}\label{eq:CCC}
\int(x^2-1)^2\,C_{k_1}C_{k_2}C_{k_3}\,dx=\frac{32\,(\bar k+4)!}{81\pi\,(2\bar k+5)\,\Gamma(\bar k+\frac52)}\,\prod_{i=1}^{3}\frac{\Gamma(\bar k-k_i+\frac52)}{(\bar k-k_i)!},\qquad \bar k=\frac{k_1+k_2+k_3}{2},
\end{equation}
when $\bar k$ is an integer with $\bar k\ge\max(k_1,k_2,k_3)$, and it vanishes otherwise. With Eq.~\eqref{eq:TC}, $T_nS_J(12)$ is $(x^2-1)^2$ times a combination of $x\,C_{n-2}C_{\ell_1-2}C_{\ell_2-2}$, $C_{n-2}C_{\ell_1-3}C_{\ell_2-2}$ and $C_{n-2}C_{\ell_1-2}C_{\ell_2-3}$, so $s_n(12)$ is a sum of four integrals of the form~\eqref{eq:CCC}. The same holds for $\tilde s_n(12)$. The integrands of Eqs.~\eqref{eq:IJaxial}, \eqref{eq:Ic}, \eqref{eq:vt} and~\eqref{eq:alpha} are $(x^2-1)^2$ times polynomials in $x$ and in four of the $C_k$. The expansion
\begin{equation}\label{eq:CC}
C_{k_1}C_{k_2}=\sum_{k_3}\frac{\int(x^2-1)^2\,C_{k_1}C_{k_2}C_{k_3}\,dx}{\int(x^2-1)^2\,C_{k_3}^2\,dx}\;C_{k_3},\qquad
\int(x^2-1)^2\,C_k^2\,dx=\frac{2\,(k+4)!}{9\,k!\,(2k+5)},
\end{equation}
with $k_3=|k_1-k_2|,|k_1-k_2|+2,\dots,k_1+k_2$, turns each of them into a finite sum of products of two integrals of the form~\eqref{eq:CCC}. The integrands of Eqs.~\eqref{eq:IJ} and~\eqref{eq:beta} contain terms with a single factor of $x^2-1$, to which Eq.~\eqref{eq:CCC} does not apply. Integrations by parts bring them to the same form.

\emph{Checks.} For the example of the main text, $I_{\rm c}=2048/75$, and the contact term and the pairings $(12|34)$ and $(13|24)+(23|14)$ contribute $\frac{512}{2475}$, $-\frac{32}{189}$ and $\frac{5888}{51975}$, in units of $\sqrt{15}/\pi$, to $I_3=I_{\ell_4}/2!$. Their sum is Eq.~\eqref{eq:Ivalue}. Equation~\eqref{eq:general} reproduces the entries $c_{\rm GR}$ of Table~\ref{tab:resp} and the family $(2,2,\ell,\ell+2)$ for $\ell=3,\dots,9$. It also agrees with the order-by-order solution of App.~\ref{app:gauge} for 495 multiplets with $\ell_i\le12$ and for 100 random multiplets with $\ell_i\le30$.

\emph{Channel couplings.} $I_{\ell_4}$ is linear in each of the four harmonics, so Eq.~\eqref{eq:general} determines the quartic Lagrangian. With the matching of App.~\ref{app:operators} and in units $M=1$, the fourth derivative of $\mathcal L_{\rm tidal}$ with respect to the amplitudes of $Y_1,\dots,Y_4$ in $\phi_{\rm tide}$ is $1/8\pi$ times the braces of Eq.~\eqref{eq:general}. With Eqs.~\eqref{eq:crossing} and~\eqref{eq:four} the braces become a sum over the $\Pi_J(12|34)$ alone, and the coefficient of $\Pi_J(12|34)$ is the braces of Eq.~\eqref{eq:channel}. Its terms are the exchange in the pairing $(12|34)$, the contact term, which Eq.~\eqref{eq:four} gives to the polar $J$ only, and the exchanges in the other two pairings, where $J'$ runs over the channels of the pairing in each term. Replacing each $Y_i$ by the angular profile of the tide of multipole $\ell_i$ gives Eq.~\eqref{eq:Lchannel}.

For $(\ell_1,\ell_2,\ell_3,\ell_4)=(2,2,3,3)$ the braces of Eq.~\eqref{eq:channel} are $\frac{7168}{495}$, $-\frac{896}{33}$ and $-\frac{3584}{405}$ for $J=0,2,4$, and Eq.~\eqref{eq:Lchannel} equals $M^{11}\sum_i\kappa^{(2233)}_iO^{(2233)}_i$ with the couplings of Eq.~\eqref{eq:k2233}. We checked the same equality on random tides for the other multiplets of Table~\ref{tab:couplings}, and that Eq.~\eqref{eq:Lchannel} vanishes for $(2,2,2,2)$, $(2,2,2,4)$ and $(2,2,2,6)$.

\emph{Example: the family $(2,2,\ell,\ell+2)$.} For $(\ell_1,\ell_2,\ell_3,\ell_4)=(2,2,\ell,\ell+2)$ with $\ell\ge3$, Eq.~\eqref{eq:channel} can be evaluated with $\ell$ kept symbolic. The pairing $(12|34)$ has the polar channels $J=2,4$ and the axial channel $J=3$, and the other two pairings have the polar channels $J'=\ell,\ell+2$ and the axial channel $J'=\ell+1$. Each sum over $n$ in Eq.~\eqref{eq:IJ} has one term, $n=3$ in the pairing $(12|34)$ and $n=\ell+1$ in the other two. In the pairing $(12|34)$ this term is
\begin{equation}\label{eq:familyexchange}
\frac{s_3(12)\,s_3(34)}{N_3\,(12-L_J)}=N_{\ell+2}\times
\begin{cases}\dfrac{10\,[\ell^2(\ell+3)^2+20\,\ell(\ell+3)+144]}{(\ell-1)(\ell+4)}&(J=2),\\[10pt]
-\dfrac{52\,[11\,\ell^2(\ell+3)^2+122\,\ell(\ell+3)+1136]}{45\,(\ell-1)(\ell+4)}&(J=4).\end{cases}
\end{equation}
The other integrals are evaluated in the same way, with $T_\ell\propto(x^2-1)\,C^{(5/2)}_{\ell-2}$ and $T_2=x^2-1$, and the $3j$ and $6j$ symbols are sums of a fixed number of terms. The braces of Eq.~\eqref{eq:channel} vanish for $J=3$, and for $J=4$ and $J=2$ they are
\begin{equation}\label{eq:familybraces}
\{\cdots\}_{4}=N_{\ell+2}\,\frac{4\,(\ell-2)(\ell+5)\,[5\,\ell^2(\ell+3)^2+64\,\ell(\ell+3)+168]}{3\,\ell(\ell+1)(\ell+2)(\ell+3)},\qquad
\{\cdots\}_{2}=-\frac{3\,\ell(\ell+3)}{(2\ell-1)(2\ell+7)}\,\{\cdots\}_{4}.
\end{equation}
For the tide $Y_{22}+Y_{\ell0}$ of App.~\ref{app:operators}, only the channel $J=4$ contributes to the response along $Y_{\ell+2,4}$ and to the applied product, so the ratio $\hat k$ of Eq.~\eqref{eq:khat} is $\{\cdots\}_{4}/[4(2\ell+5)]$,
\begin{equation}\label{eq:familykhat}
\hat k=\frac{2\,(\ell-2)(\ell+4)(\ell+5)\,(\ell-1)!\,\ell!}{3\,[(2\ell+5)!!]^2}\,\big[5\,\ell^2(\ell+3)^2+64\,\ell(\ell+3)+168\big].
\end{equation}
At large $\ell$, $R_{\rm nat}/M=\hat k^{1/(2\ell+7)}$ tends to $1/2$, the horizon radius in isotropic coordinates. The couplings of the operators $O_1$ and $O_2$ of the family (App.~\ref{app:operators}) follow by evaluating Eq.~\eqref{eq:Lchannel} and the two operators on the harmonics $Y_{21},Y_{21}$ or $Y_{22},Y_{20}$ together with $Y_{\ell\ell}$ and $Y_{\ell+2,-\ell-2}$. The tensors of the last two are products of the null vector $(1,i,0)$ or of its conjugate. This gives
\begin{equation}\label{eq:familykappa}
\kappa_2=\frac{2^{\ell+3}\,(2\ell+5)\,(\ell+3)!}{(\ell-1)!\,(2\ell+7)!}\,\hat k,\qquad
\kappa_1=-\frac{\ell+1}{2\ell-1}\,\kappa_2 .
\end{equation}
Equations~\eqref{eq:familykhat} and~\eqref{eq:familykappa} reproduce the table of App.~\ref{app:operators} for $\ell=3,\dots,9$, and agree with the values computed multiplet by multiplet for $\ell\le40$. Their factor $\ell-2$ vanishes at $\ell=2$, where the $(2,2,2,4)$ coupling vanishes.

\end{document}